\documentclass[sigconf,nonacm,balance=false]{acmart}
\usepackage{array,mathtools}
\usepackage{multirow} 
\usepackage{placeins,algorithm,algorithmic,xurl}
\usepackage{enumitem} 
\AtBeginDocument{\sloppy} %

\DeclareMathOperator{\Normalize}{Normalize}
\DeclareMathOperator{\MergeSummary}{MergeSummary}
\providecommand{\doi}[1]{\url{https://doi.org/#1}}

\newcommand{\Call}[2]{\ifmmode\text{\textsc{#1}}(#2)\else\textsc{#1}(#2)\fi}

\newcommand{\Oh}[1]{{\mathcal O}\left({#1}\right)}

\newcommand{\Th}[1]{{\Theta}\left({#1}\right)}

\newcommand{\hide}[1]{}
\newcommand{\para}[1]{\vspace{0.2cm}\noindent\textbf{#1.}}

\newcommand{\highlight}[1]{\textit{\textbf{#1}}}

\newcommand{\defn}[1]{\textit{\textbf{#1}}}

\makeatletter
\newcommand{\BEGININDENT}{\begin{ALC@g}}
\newcommand{\ENDINDENT}{\end{ALC@g}}
\makeatother

\newcommand*{\SHOWNOTES}{}%

\ifdefined\DISABLETODONOTES
    \usepackage[disable]{todonotes}
\else
    \usepackage[colorinlistoftodos,prependcaption,textsize=tiny]{todonotes}
\fi

\usepackage{marginnote}

\reversemarginpar

\ifdefined\DISABLETODONOTES
   \ifdefined\SHOWNOTES

   \fi
\else
   \setuptodonotes{linecolor=red,backgroundcolor=green!30,bordercolor=black,noinline,fancyline}

\fi

\begin{document}
\title[Locality, Parallelism, and Sparsity in Exact Self-Attention on Multicores]{Locality, Parallelism, and Sparsity\\ in Exact Self-Attention on Multicores}

\author{Russell Bentley}
\affiliation{%
  \institution{Stony Brook University}
  \city{Stony Brook}
  \state{NY}
  \country{USA}}

\author{Yong Chen}
\affiliation{%
  \institution{Stony Brook University}
  \city{Stony Brook}
  \state{NY}
  \country{USA}}

\author{Rezaul Chowdhury}
\authornote{Corresponding author.}
\email{rezaul@cs.stonybrook.edu}
\affiliation{%
  \institution{Stony Brook University}
  \city{Stony Brook}
  \state{NY}
  \country{USA}}

\author{Aaron Gregory}
\affiliation{%
  \institution{Stony Brook University}
  \city{Stony Brook}
  \state{NY}
  \country{USA}}

\begin{abstract}
We present cache-oblivious algorithms for exact dense and sparse
self-attention on shared-memory multicores. The forward and
backward passes recursively subdivide the same grid of query--key
pairs. For $N$ tokens and head dimension $d$, each sequential
dense pass performs $\Theta(N^2d)$ work and uses $\Theta(Nd)$
words of space, including the output matrices. With an ideal cache of
$M=\Omega(\max\{B,d^2\})$ words and $B$ words per line, each pass incurs
$O(1+Nd/B+N^2d^2/(BM))$ I/Os. This bound is optimal among
algorithms that compute all $N^2$ scores by classical dot products
during that pass. In this class, both passes are optimally
cache-adaptive with constant-factor I/O-speed augmentation for
$M(t)=\Omega(\max\{d^2,B(1+\log N)\})$.

Two parallel versions and a hybrid of the two preserve the
dense work bound. Shared buffers give $\Theta(Nd)$ span and
space per pass. Private buffers let us compute all three
gradients in one traversal. For fixed $d$, the hybrid version
achieves $\Theta(\log^2 N)$ span using $\Theta(N^2/\log^2 N)$
space per pass. We also skip masked
blocks, exploit runs of zeros within rows, and aggregate
contributions from zero rows. With a mask $P$ alone, each
sequential pass performs $\Theta(Nd+\sigma d+\nu(P))$ work for
$\sigma$ allowed pairs and $\nu(P)$ nodes inspected in the supplied mask quadtree.

On three Xeon systems at $N=2^{20}$ and $d=64$, our fastest dense
forward pass takes $4$--$7\%$ less time than our CPU implementation
of FlashAttention-2. Our backward pass with private buffers takes
$3\%$ and $20\%$ less time on two systems and $6\%$ more on the third,
using $10$--$17$ times as much memory above the inputs.
At $N=2^{18}$ and $d=64$, a $99\%$-sparse block-random mask gives
forward and backward speedups of $36$--$70\times$ and $29$--$54\times$,
respectively, over the fastest dense implementations tested.
At the same sparsity, a banded mask gives only $4.4$--$9.7\times$ 
forward speedup. Sparse timings exclude preprocessing.
\end{abstract}



\maketitle

\section{Introduction}
\label{sec:intro}

In this paper, we present cache-oblivious recursive algorithms for
exact self-attention on shared-memory multicore CPUs.
Self-attention is a central operation in the transformers
underlying autoregressive large language models (LLMs), which
predict the next token from the preceding ones~\citep{transformer,brown2020gpt3}.
It updates each token's representation by taking a weighted average
of vectors derived from the tokens it can attend to. Computing these
averages for a sequence of $N$ tokens can require $N^2$ weights.
We recursively subdivide the $N\times N$ grid of token pairs to
compute both the output and the gradients needed during training
without storing the entire table of weights. The same subdivision
allows us to reuse data across cache levels, exploit
structural and numerical sparsity, and trade space for parallelism.

Multicore CPUs are a practical target for local LLM inference. A user running
an LLM locally may have a multicore CPU and no dedicated GPU.
In an Intel-sponsored IDC survey of 377 IT decision-makers at
large U.S. and Canadian organizations already using CPUs with
built-in AI acceleration, $16\%$ of respondents reported deploying
LLMs on conventional CPUs without GPUs and $36\%$ on AI-accelerated
CPUs without GPUs~\citep[p.~15]{rutten2025processors}.

CPUs can also serve latency-sensitive requests.
Roblox used CPUs for its DistilBERT classifier so that it could
process individual requests without waiting to form a batch.
The service handled more than a billion requests per day with a
median latency below $20$~ms~\citep{roblox2020bert}. Even on
GPU-equipped servers, computing attention on the CPU can save
GPU memory. For example, NEO keeps the keys and values of selected
requests in host memory and computes their decoding attention on
the CPU, avoiding repeated transfers to the GPU~\citep{jiang2025neo}.

\para{Preliminaries}
A transformer layer typically computes several weighted averages
for each token, one in each of its \emph{attention heads}~\citep{transformer}.
Each head multiplies the vector representing token $i$ by three
matrices learned during training to obtain its \emph{query} $q_i$,
\emph{key} $k_i$, and \emph{value} $v_i$. The query and key have
the same dimension since we take their dot product. The value can
have a different dimension. We consider one head and assume, as
is common, that all three vectors have $d$ coordinates. We store
$q_i$, $k_i$, and $v_i$ as the $i$th rows of the $N\times d$
matrices $Q$, $K$, and $V$, respectively.

The \emph{forward pass} computes a weighted average of the values
for each query. Let $[N]=\{1,\ldots,N\}$. A fixed binary mask $P$
specifies the set $\Omega_i=\{j\in[N]:P_{ij}=1\}$ of positions to
which query $i$ can attend. In dense attention, $\Omega_i=[N]$
for every $i$. With a \emph{causal} mask, $\Omega_i=\{1,\ldots,i\}$.
For each $j\in\Omega_i$, we compute a score $S_{ij}$ by taking
the scaled dot product of $q_i$ and $k_j$. The \emph{softmax}
normalizes the exponentials of these scores to obtain weights
$A_{ij}$ that sum to one. For $\Omega_i\ne\emptyset$, we compute
row $O_i$ of the output matrix $O$ as follows.
\begin{equation}
\begin{aligned}
S_{ij}&=\frac{q_i k_j^\top}{\sqrt d},\qquad
A_{ij}=\frac{e^{S_{ij}}}{\sum_{k\in\Omega_i}e^{S_{ik}}}
\quad (j\in\Omega_i),\\
O_i&=\sum_{j\in\Omega_i}A_{ij}v_j
=\frac{\sum_{j\in\Omega_i}e^{S_{ij}}v_j}
       {\sum_{j\in\Omega_i}e^{S_{ij}}}.
\end{aligned}
\label{eq:attention}
\end{equation}
We set $A_{ij}=0$ for $j\notin\Omega_i$. If $\Omega_i=\emptyset$,
we set $O_i=\mathbf0$ without evaluating the quotient.

During training, the \emph{backward pass} computes the gradients
of the loss with respect to $Q$, $K$, and $V$. The loss $L$ is a
scalar that measures the model's prediction error. For example,
if the model assigns probability $\lambda$ to the observed next token,
a commonly used loss is $-\log\lambda$. Given the gradient
$\mathrm dO=\partial L/\partial O$ from subsequent layers, we
apply the chain rule to compute $\mathrm dQ$, $\mathrm dK$, and
$\mathrm dV$. Throughout this paper, exactness means that we
compute Equation~\eqref{eq:attention} and its derivatives in real
arithmetic for the given mask.

Processing the keys in blocks can substantially reduce the space
needed for dense attention. For example, at $N=2^{20}$ and $d=64$,
each single-precision input matrix occupies $256$~MiB, whereas
storing the scores for one head requires $4$~TiB. Online softmax
lets us accumulate the numerator and denominator of $O_i$ over
successive blocks of keys~\citep{online-softmax,rabe-staats}.
FlashAttention uses blocks to reuse data in on-chip GPU memory
and recomputes the attention weights during the backward
pass~\citep{flashattention,flashattention2}.

\para{Recursive Divide-and-Conquer for Self-Attention}
A key advantage of using recursive divide and conquer 
on a multicois that it
allows us to exploit locality, parallelism, and sparsity at
different levels of the same recursion tree. For example,
once we have generated enough tasks to keep all cores busy
or exhausted the space available for storing private partial
results, we can still benefit from further subdividing the
blocks assigned to individual tasks. A block whose data fit
in the shared last-level cache may need to be subdivided
further to exploit temporal locality in the smaller private
caches of a core. Further subdivision can also expose entire
blocks of query--key pairs that we can skip. For example,
under a causal mask, which allows a pair $(i,j)$ if and only
if $j\leq i$, we cannot skip a square block along the main
diagonal of the query--key grid. However, we can skip its
entire upper-right quadrant and apply the same observation
recursively to its two diagonal quadrants.

Drawing on recursive algorithms for computations on structured
grids~\citep{ChowdhuryRa06,gep-spaa07,chowdhury2008multicore},
we bisect both the query interval and the key interval of a
square block and recurse on the four resulting blocks. We stop at
a fixed side length $b=\Theta(1)$. Our algorithms are
\emph{cache-oblivious} since they make no decisions based on
the cache capacity $M$ or the cache-line length $B$
\citep{cache-oblivious}.

The two passes differ in how they combine the results of the
recursive calls. For each query, the forward pass combines
the partial numerators and denominators from the two halves
of the key interval and normalizes the result only after
processing all allowed keys. The backward pass uses the
normalization statistics saved for the entire row to recompute
each weight where it is needed. It adds the contributions to
a query gradient across key intervals and those to a key or
value gradient across query intervals.

A depth-first traversal is \emph{cache-efficient} because it
exploits \emph{temporal locality}, reusing recently accessed data
before the corresponding cache lines are evicted. Consider a
dense block of $n$ queries and $n$ keys. In either pass, we
perform $\Theta(n^2d)$ work on $\Theta(nd)$ words of inputs and
partial results. Once these data fit in cache, we can reuse the
same keys and values for all $n$ queries before leaving the
block. Thus, processing all $n^2$ pairs incurs only $O(1+nd/B)$
I/Os, the cost of scanning the rows once. The same argument
applies at each level of the cache hierarchy.

The cache space available to a computation can also change during
a single pass. For example, other tasks may start or finish,
changing our share of the last-level cache~\citep{autogen,bhattacharya2022cache,BenderChDa2020}.
If our share shrinks, we can still reuse data within smaller blocks. If it grows, we
can retain rows across successive children of a larger block.
We analyze both passes over the entire sequence of cache sizes
in the cache-adaptive model of \citet{bendercacheadaptive}.

Reusing keys and values across queries complicates parallelization
of the backward pass. Two cores processing different
queries can read the same keys and values and update disjoint
output rows. During backpropagation, however, both queries
contribute to the gradients of the same keys and values. We
can avoid concurrent updates to a gradient row by assigning it
to a single task at a time or by letting tasks accumulate
partial gradients in private buffers and combining them
afterward. With shared buffers, we compute the
query gradients in one traversal and the key and value gradients
in a second. With private buffers, we can compute all three in
one traversal. In our implementation, the second traversal
increases the number of matrix products per leaf block from
five to seven.

We exploit two kinds of sparsity to reduce the work of both
passes. First, we skip a block if the mask excludes every pair.
Longformer and BigBird impose such \emph{structural sparsity} by
restricting the positions each query can attend to~\citep{longformer,bigbird}.
FlexAttention and FlashMask also exploit masks to reduce the work
of computing attention~\citep{flexattention,flashmask,flashmask3}.

Second, even when the mask allows every pair in a block, zeros in
the input may let us compute the contribution of the entire block
at once. \emph{Numerical sparsity} arises when entries of $Q$, $K$, $V$,
or $\mathrm dO$ are exactly zero. Even in an otherwise nonzero
row, a contiguous run of zeros in $q_i$ or $k_j$ lets us omit
the corresponding products in $q_i k_j^\top$. A run of zeros
in $v_j$ lets us omit the corresponding terms in the numerator
of $O_i$ in Equation~\eqref{eq:attention}. An allowed position
still contributes to the denominator even if both its key and
its value are zero.

To see how we can account for many such positions at once, let
$r_i$ count the indices $j\in\Omega_i$ for which $k_j=v_j=\mathbf0$.
Together they contribute $\mathbf0$ to the numerator of $O_i$
and exactly $r_i$ to its denominator, since $e^0=1$. The count
depends on the mask. For example, if only positions $2$ and
$5$ have jointly zero keys and values, a causal mask gives
$r_3=1$ and $r_5=2$. A zero query assigns equal weight to
all its allowed keys. We can compute the average of the allowed
values once for all zero queries with the same nonempty set of
allowed positions.

In the backward pass, a zero query, key, or value can still
have a nonzero gradient. For example, even if $k_j=v_j=\mathbf0$,
each query $i$ allowed to attend to position $j$ contributes
$A_{ij}\,\mathrm dO_i$ to $\mathrm dV_j$. If $\mathrm dO_i=\mathbf0$,
however, we can skip all gradient contributions from query $i$.
Other queries can still contribute to $\mathrm dK_i$ and
$\mathrm dV_i$.

\para{Our Contributions}
We use the same recursive decomposition for dense and sparse
self-attention, in both the forward and backward passes.
Our main results are as follows.
\begin{enumerate}

\item[$\bullet$] \textbf{Sequential dense attention.}
Each in-place pass performs $T_1=\Theta(N^2d)$ work (sequential
running time) and uses $\Theta(Nd)$ space, of which only
$\Theta(N)$ is auxiliary. With row-major storage and an initially
empty ideal cache of $M=\Omega(\max\{B,d^2\})$ words, each
pass incurs $O(1+Nd/B+N^2d^2/(BM))$ I/Os.
Applying the counting argument of \citet{attention-io}, we prove
that the bound is tight for \emph{both} passes among algorithms
that compute all $N^2$ scores from $Q$ and $K$ by classical dot
products during that pass~(Theorem~\ref{thm:dense-sequential}).

Both passes are also \emph{optimally cache-adaptive} in this
class if the cache capacity $M(t)$ at every I/O step $t$ is
$\Omega(\max\{d^2,B(1+\log N)\})$~(Theorem~\ref{thm:dense-ca}).
With a constant-factor increase in I/O speed, each pass finishes
no later than any memory-monotone algorithm in the class on the
same sequence of cache sizes. A memory-monotone algorithm slows
down by at most a constant factor when given more
memory~\citep{bendercacheadaptive,bender2016}.

\vspace{0.1cm}
\item[$\bullet$] \textbf{Parallel dense attention.}
We give two parallel versions of our sequential algorithms
and a hybrid of the two. All three preserve the $\Theta(N^2d)$
work of each dense pass in the binary-forking model
(Theorem~\ref{thm:dense-parallel-work}).
\textsc{ParAttentionShared} processes the four children in two
successive batches. The two calls in each batch update disjoint
rows of the shared arrays. The backward pass computes $\mathrm dQ$
in one traversal and $\mathrm dK$ and $\mathrm dV$ in a second.
The span $T_\infty$ (the length of a longest dependence path)
and peak space usage $S$ are both $\Theta(Nd)$ per pass.

\textsc{ParAttentionPrivate} gives each child a private buffer,
allowing all four children to run concurrently. It computes all
three gradients in one traversal. We limit the space for private
buffers by giving the root a task budget $r=4^k\leq(N/b)^2$,
independent of the number $p$ of processors. After $k$ levels,
we process each of the $r$ blocks of side $s=N/\sqrt r$
sequentially. In \textsc{ParAttentionHybrid}, we use
\textsc{ParAttentionShared} to process each such block in
parallel without allocating additional private buffers.

For either pass, the private and hybrid versions use
$\Theta(Nd\sqrt r)$ space in the worst case. With
$\Lambda_r=(1+\log r)(1+\log(Nd))$, their respective spans are
$T_{\infty,\rm private} = \Theta(s^2d+\Lambda_r)$
and $T_{\infty,\rm hybrid} = \Theta(sd+\Lambda_r)$.

\hide{
\[
\begin{aligned}
T_{\infty,\rm private}&=\Theta(s^2d+\Lambda_r),\\
T_{\infty,\rm hybrid}&=\Theta(sd+\Lambda_r).
\end{aligned}
\]
}

For fixed $d$, the hybrid version achieves $\Theta(\log^2 N)$
span using $\Theta(N^2/\log^2 N)$ space. In a sequential
depth-first execution, the shared version retains the I/O
bound of the in-place algorithm. The same holds for the
private and hybrid versions if $s\geq M/d$
(Theorem~\ref{thm:dense-parallel-serial-io}).

\vspace{0.1cm}
\item[$\bullet$] \textbf{Sequential sparse attention.}
We give exact pruning and aggregation rules that apply even when
structural and numerical sparsity occur together
(Section~\ref{sec:sparsity}). Each pass uses $\Theta(Nd)$ space.
With a mask $P$ alone, either pass
performs $\Theta(Nd+\sigma d+\nu(P))$ work, where
$\sigma=\sum_i|\Omega_i|$ and $\nu(P)$ counts the nodes inspected
in the supplied compressed quadtree
for $P$. Our I/O bounds
account for the distribution of the allowed pairs among the
blocks that fit in cache.

Without a mask, let $\bar z_{KV}$ count the positions at which
the key or the value is nonzero. Aggregating the contributions
of the remaining positions gives $\Theta(Nd(1 + \bar z_{KV}))$ work
per pass. If all queries are
zero, we compute the forward pass in $\Theta(Nd)$ work and the
backward pass in $O(Nd^2)$ work by sharing
$\sum_j v_j^\top k_j$ and $\sum_j k_j$ across queries.
These bounds include the work of identifying rows in which
all $d$ entries are zero and computing prefix counts. We can
further reduce the work by \emph{skipping products on known runs of
zeros} within otherwise nonzero rows.

\vspace{0.1cm}
\item[$\bullet$] \textbf{Parallel sparse attention.}
With shared buffers, each pass preserves the sequential work bound
and uses $\Theta(Nd)$ space. In the private and hybrid versions,
initializing and merging the buffers takes
$O(Nd\min\{\sqrt r,\sqrt{\sigma}\})$ additional work.
For a diagonal mask with all rows active, expanding the private
recursion down to the leaves increases the work from $\Theta(Nd)$
to $\Theta(Nd\log N)$. With structural sparsity alone, the hybrid
version retains the dense span upper bound. With numerical sparsity,
processing even one large block directly can dominate the span
(Section~\ref{sec:sparse-parallel}). For dense and sparse inputs,
we also bound the number of cache misses under randomized work
stealing with noninterfering private caches and under a greedy
parallel depth-first schedule with a shared cache.

\vspace{0.1cm}
\item[$\bullet$] \textbf{Multicore performance.}
We evaluate our C\texttt{++}/OpenCilk implementations on 48-core
Skylake, 80-core Ice Lake, and 112-core Sapphire Rapids systems
with $d=64$~(Section~\ref{sec:experimental-details}). At $N=2^{20}$,
our fastest recursive dense forward pass on each machine takes
$4$--$7\%$ less time than our CPU implementation of FlashAttention-2.
Compared with the faster of our two FlashAttention-2 backward
implementations, which uses locks, our version with private
buffers takes $3\%$
less time on Ice Lake, $20\%$ less on Sapphire Rapids, and $6\%$
more on Skylake. Its peak memory use above the inputs is
$7.4$--$13.3$~GiB, compared with about $0.8$~GiB for either
FlashAttention-2 or our version with shared buffers.

At high sparsity, the distribution of the remaining work has a
large effect on speedup. At $N=2^{18}$, we compare each pass with shared
buffers against the fastest dense implementation of that pass on
the same machine. With $99\%$ of the pairs masked, a block-random
mask gives forward and backward speedups of $36$--$70\times$ and
$29$--$54\times$, respectively. A banded mask at the same sparsity
gives a forward speedup of only $4.4$--$9.7\times$. Most of the work
lies in the two diagonal children, which run in successive batches.
With all pairs allowed, setting $99\%$ of the rows of $K$ and $V$
jointly to zero in aligned groups of $256$ gives a forward speedup
of $47$--$69\times$. These experiments vary one type of
sparsity at a time. We time the traversal of the mask
quadtree. We exclude the cost of constructing the quadtree,
identifying active rows, and computing prefix counts.
\end{enumerate}

\section{Cost Models}
\label{sec:model}

In this section, we describe the cost models we use to analyze
parallelism, space usage, and data locality in our self-attention
algorithms. We use the binary-forking model to bound the work
and span of each pass. We measure space usage in words and
analyze I/O complexity in the two-level I/O and ideal-cache
models, both of which assume a cache of fixed size. We also use
the cache-adaptive model to study how efficiently our algorithms
use the available cache space as it grows or shrinks during
execution.

\para{Model of Parallel Computation}
We analyze the theoretical complexities of our multithreaded (parallel) algorithms in the \highlight{binary-forking model} \cite{CormenLeRiSt2009,blelloch2020optimal}.
With binary forking one needs $\Th{\log k}$ time to fork $k$ threads, which unlike the the classic PRAM model \cite{shiloach1981finding} realistically captures the way forking is implemented in modern multithreaded programming languages. We use two measures to model complexity: \highlight{work} and \highlight{span}. Let $T_p(n)$ denote a program's running time on input size $n$ when run on a $p$-processor machine. Then $T_1(n)$ and $T_{\infty}(n)$ are called the program's \textit{work} and \textit{span}, respectively. Under a greedy scheduler, $T_p(n) = \Oh{T_1(n) / p + T_{\infty}(n)}$.

\para{Space Complexity}
We define the \defn{space complexity} $S$ of an algorithm as
the maximum number of words it uses at any one time. We include
the space occupied by the output matrices and exclude that
occupied by the read-only inputs. In a parallel execution, we
count shared storage only once and include all private storage
in use at the same time. We measure the \defn{auxiliary space}
$S_{\rm aux}$ in the same way, except that we also exclude
the output matrices.

\para{I/O Models}
Memory on modern machines is typically organized in a hierarchy 
with registers in the lowest level followed by several levels of 
caches (L1, L2 and possibly L3), RAM, and disk.
The access time and size of each level increases with its depth,
and data is transferred between adjacent levels in blocks.

Performance of an algorithm w.r.t. a memory hierarchy
can be measured in the \defn{two-level I/O model} \cite{AggarwalVi88} that
consists of a cache 
of size $M$, and an arbitrarily large main memory  partitioned 
into blocks of size $B$. An algorithm causes a 
cache-miss if it references a block 
that does not reside in the cache.
The \defn{cache (or I/O) complexity} of an algorithm is
the number of cache-misses it incurs. 

The \defn{ideal-cache model} \cite{cache-oblivious} extends
the two-level I/O model with an additional requirement
that algorithms must remain oblivious of $M$ and $B$.
The model assumes an optimal offline cache replacement policy,
which can be approximated to within a constant factor
by standard cache replacement methods such as LRU and FIFO.
Cache-oblivious algorithms are flexible and
portable, and simultaneously adapt to all levels of a multi-level memory
hierarchy. 
Numerous cache-oblivious algorithms have been designed
\cite{cache-oblivious,BenderDeFa00,BenderCoRa02,BenderBrFa03,BenderDuIa04,BrodalFaJa02,
FrigoSt05,Kasheff04,BenderKuTe11,ChowdhuryLeRa10,ChowdhuryRa06,gep-spaa07,ChowdhuryRa10,ChowdhuryRa04,ChowdhuryRa05,Chowdhury07,TithiGaTa2015,ahmad2021fast,AhmadBCDHZ24,Ahmad2023,tang2011pochoir}.

\para{Cache-adaptive Model}
The \defn{cache-adaptive (CA) model} \citep{bendercacheadaptive} extends
the two-level I/O and ideal-cache models by allowing the cache capacity
to vary during execution. As in the two-level I/O model, computation on
cached data is free, and each block transfer takes one time step at unit
I/O speed. As in the ideal-cache model, the system manages the cache
automatically using an optimal replacement policy. The \defn{memory
profile} $M(t)$ specifies the number of cache words available at time
$t$ and can change from one time step to the next.

An algorithm $A$ has \defn{{\textit{c}}-I/O-speed augmentation} relative to an
unaugmented algorithm $A'$ if $A$ can perform up to $c$ I/Os in the
time $A'$ takes to perform one. Both algorithms have the same cache
capacity $M(t)$ at time $t$. We call $A$ \defn{optimally cache-adaptive}
if there exists a constant $c \geq 1$ such that, for every memory
profile and all sufficiently large input sizes $N$, the worst-case
completion time of $A$ with $c$-I/O-speed augmentation is at most that
of any unaugmented algorithm solving the same problem under the same
profile~\citep{bendercacheadaptive}.

\section{Dense Self-Attention}
\label{sec:framework}

In this section, we show how to exploit both temporal locality and
parallelism in dense self-attention by recursively subdividing the
$N\times N$ grid of query--key pairs. In either pass, a depth-first
traversal performs $\Theta(n^2d)$ work on a block of side $n$
while accessing only $\Theta(nd)$ words of data. We prove that
our sequential, in-place algorithms are I/O-optimal for a fixed
cache size and optimally cache-adaptive when the cache size varies.
Both results assume that each pass computes all $N^2$ scores by
classical dot products and that the cache satisfies the respective
size requirements of Theorems~\ref{thm:dense-sequential}
and~\ref{thm:dense-ca}. We then give two parallel versions
and a hybrid of the two, all of which preserve the
$\Theta(N^2d)$ work of each pass. Shared buffers limit the
space usage to $\Theta(Nd)$ words. Private buffers let us
process all four children concurrently. The hybrid version
switches to shared buffers after a prescribed number of levels.

\subsection{The Recursive Decomposition}
The algorithms for the forward pass (Algorithm~\ref{alg:dense-forward}) and
the backward pass (Algorithm~\ref{alg:dense-backward}) traverse
the same complete recursion tree on the $N\times N$ grid of query-key
pairs. We fix a leaf side length $b=\Theta(1)$ independent of $N$ and
the cache parameters. For simplicity, we assume that $N$ and $b$ are
powers of two with $N\geq b$.

Each recursive call handles a square block $I\times J$, where $I$ and
$J$ are intervals of query and key indices, respectively. A block of
side length $b$ is a leaf. For a larger block, we bisect $I$ into
consecutive halves $I_1$ and $I_2$ and $J$ into consecutive halves
$J_1$ and $J_2$. We then recurse on the four child blocks
$I_1\times J_1$, $I_1\times J_2$, $I_2\times J_1$, and $I_2\times J_2$.
Each call uses the original row indices and receives references to the
shared read-only inputs and its output accumulators, so passing the
arrays requires no copying.

\subsection{Forward Pass}
For query $i$ and a nonempty processed key set $J$,
we retain the shifted summary
\begin{equation}
\begin{aligned}
\Sigma_i(J)&=(m_i,\ell_i,u_i),\qquad m_i=\max_{j\in J}S_{ij},\\
\ell_i&=\sum_{j\in J}{e}^{S_{ij}-m_i},\qquad
u_i=\sum_{j\in J}{e}^{S_{ij}-m_i}v_j .
\end{aligned}
\label{eq:summary}
\end{equation}
The scalars $m_i,\ell_i$ and row vector $u_i$ are the incremental
normalization statistics \cite{online-softmax,flashattention}.
For the same query $i$, let $\Sigma_L=(m_L,\ell_L,u_L)$ and
$\Sigma_R=(m_R,\ell_R,u_R)$ summarize disjoint key sets $J_L,J_R$.
Define the row-summary merge function
\begin{equation}
\MergeSummary(\Sigma_L,\Sigma_R):=(m,\ell,u),
\label{eq:merge-function}
\end{equation}
whose output summarizes $J_L\cup J_R$ for that query. For nonempty inputs,
its components are
\begin{equation}
\begin{aligned}
m&=\max\{m_L,m_R\},\quad
\alpha={e}^{m_L-m},\quad\beta={e}^{m_R-m},\\
\ell&=\alpha\ell_L+\beta\ell_R,\qquad
u=\alpha u_L+\beta u_R .
\end{aligned}
\label{eq:merge}
\end{equation}
We abbreviate $\MergeSummary(\Sigma_L,\Sigma_R)$ with the notation $\Sigma_L\oplus\Sigma_R$; it rescales and combines summaries,
rather than adding their components. We use the function
name explicitly in pseudocodes. Before Equation~\eqref{eq:merge} is evaluated, an empty
input $(-\infty,0,\mathbf0)$ returns the other input, including when both
are empty, so no difference of infinities is computed.

For a new key $j$, $(S_{ij},1,v_j)$ is its singleton summary:
the shifted exponential is one. Algorithm~\ref{alg:dense-forward}
merges this singleton with the summary of keys already processed for
query $i$. We update the numerator vector in place, one coordinate 
at a time, so the merge requires only $O(1)$ additional space and no vector copies.

The forward wrapper \textsc{DenseForwardWrp} initializes shared arrays $(m,\ell,U)$ to empty
summaries and calls \textsc{DenseForward} on $[N]^2$.
It then normalizes each completed row using
\begin{equation}
\Normalize(u,\ell)=
\begin{cases}u/\ell,&\ell>0,\\ \mathbf0,&\ell=0.\end{cases}
\label{eq:normalize}
\end{equation}
For each query $i$, we set $O_i=\Normalize(U_{i,:},\ell_i)$.
If the mask excludes all keys for query $i$, then $\ell_i=0$ and
$\Normalize$ returns the zero vector. We save the final values of
$m$ and $\ell$ for the backward pass.

\begin{algorithm}[t]
\small
\caption{Complete sequential dense forward}
\label{alg:dense-forward}
\begin{algorithmic}[1]
\STATE \textbf{procedure} \textsc{DenseForwardWrp}($Q,K,V$)
\BEGININDENT
 \STATE Allocate $\Sigma=(m,\ell,U)$ for $N$ query rows
 \STATE $\Sigma_i\gets(-\infty,0,\mathbf0)$ for all $i$
 \STATE \textsc{DenseForward}($[N],[N],\Sigma$)
 \STATE $U_{i,:}\gets\Normalize(U_{i,:},\ell_i)$ for all $i$
 \STATE \textbf{return} $(U,m,\ell)$
\ENDINDENT
\STATE \textbf{end procedure}
\smallskip
\STATE \textbf{procedure} \textsc{DenseForward}($I,J,\Sigma$)
\BEGININDENT
 \IF{$|I|\leq b$ and $|J|\leq b$}
  \FORALL{$(i,j)\in I\times J$ sequentially}
   \STATE $S_{ij}\gets q_i k_j^\top/\sqrt d$
   \STATE $\widehat\Sigma\gets(S_{ij},1,v_j)$
   \STATE $\Sigma_i\gets\MergeSummary(\Sigma_i,\widehat\Sigma)$
  \ENDFOR
  \STATE \textbf{return}
 \ENDIF
 \STATE Split $I,J$ into $I_1,I_2$ and $J_1,J_2$
 \FORALL{$(a,c)\in\{1,2\}^2$ sequentially}
  \STATE \textsc{DenseForward}($I_a,J_c,\Sigma$)
 \ENDFOR
\ENDINDENT 
\STATE \textbf{end procedure}
\end{algorithmic}
\end{algorithm}

\vspace{0.2cm}
\begin{lemma}[Forward composition]
\label{lem:composition}
Equation~\eqref{eq:merge} produces the summary of the union of disjoint
key sets and is associative in real arithmetic with the empty identity.
Consequently any traversal covering each allowed pair once gives
Equation~\eqref{eq:attention} after final normalization.
\end{lemma}
\vspace{-0.5cm}
\begin{proof}
Rescale each exponential to the maximum over the union. Its contribution
to $\ell$ and $u$ is independent of the subdivision. Empty rows retain
the identity and normalize to zero.
\end{proof}

\subsection{Backward Pass}

The backward pass (Algorithm~\ref{alg:dense-backward}) computes each
attention weight at the leaf where it uses that weight to accumulate
gradients. For query $i$ and an allowed key $j$, let $a_{ij}=A_{ij}$
denote the weight assigned to $v_j$ in $O_i$. When \textsc{DenseBackward}
visits $(i,j)$, it recomputes $S_{ij}=q_i k_j^\top/\sqrt d$ and obtains
$a_{ij}$ from the final normalization statistics $(m_i,\ell_i)$ saved
by the forward pass. These statistics summarize the entire set
$\Omega_i$ of keys allowed for query $i$, including keys outside the
current leaf. The implementation stores the log normalizer
$L_i=m_i+\log\ell_i$ for each nonempty row and computes the same weight
as $A_{ij}={e}^{S_{ij}-L_i}$. Computing scores at the leaves in both
passes avoids storing an $N\times N$ score matrix.

Given the gradient $\mathrm dO$ of the loss with respect to $O$,
\textsc{DenseBackwardWrp} allocates zero-initialized accumulators
$\Delta Q$, $\Delta K$, and $\Delta V$ for $\mathrm dQ$, $\mathrm dK$,
and $\mathrm dV$, respectively. It computes
$D_i=\mathrm dO_iO_i^\top$ once per query and calls \textsc{DenseBackward}
on $[N]\times[N]$. As in the forward pass,
each nonleaf call bisects the query interval $I$ and the key interval
$J$ and recurses on the four blocks $I_a\times J_c$ for
$a,c\in\{1,2\}$. At a leaf, the loop computes $h_{ij}$, the derivative
of the loss with respect to $S_{ij}$, and adds the contributions of
$(i,j)$ to the selected gradient rows according to
\begin{equation}
\begin{aligned}
a_{ij}&={e}^{S_{ij}-m_i}/\ell_i,\\
h_{ij}&=a_{ij}(\mathrm dO_i v_j^\top-D_i),\\
\mathrm dV_j&\mathrel{+}=a_{ij}\mathrm dO_i,\\
\mathrm dQ_i&\mathrel{+}=h_{ij}k_j/\sqrt d,\qquad
\mathrm dK_j\mathrel{+}=h_{ij}q_i/\sqrt d .
\end{aligned}
\label{eq:pair}
\end{equation}

The dense leaf loop processes every pair in $I\times J$. With a fixed
mask, the corresponding traversal processes only pairs with
$j\in\Omega_i$, so $\ell_i>0$ whenever the algorithm evaluates
$a_{ij}$. If $\Omega_i$ is empty, $\ell_i=0$ and the leaf loop makes
no gradient additions for that query.

The mode $\mu$ selects which additions in Equation~\eqref{eq:pair} the
loop performs. The sequential wrapper uses mode ``$\mathrm{all}$'' to
accumulate all three gradients in one traversal. In the parallel
schedule that assigns disjoint gradient rows to concurrent tasks, one
traversal uses mode ``$Q$'' to update $\Delta Q_i$, and a second uses mode
``$KV$'' to update $\Delta K_j$ and $\Delta V_j$. Each traversal
recomputes $a_{ij}$ and $h_{ij}$ when it visits $(i,j)$ and discards
both scalars after the selected additions.

\begin{algorithm}[t]
\small
\caption{Complete dense backward; mode $\mu$ selects which gradients are updated}
\label{alg:dense-backward}
\begin{algorithmic}[1]
\STATE \textbf{procedure} \textsc{DenseBackwardWrp}($Q,K,V,O,\mathrm dO,m,\ell$)
\BEGININDENT
 \STATE Allocate $\Gamma=(\Delta Q,\Delta K,\Delta V)$; zero all arrays
 \STATE $D_i\gets\mathrm dO_iO_i^\top$ for all $i$
 \STATE \textsc{DenseBackward}($[N],[N],\Gamma,\mathrm{all}$)
 \STATE \textbf{return} $(\Delta Q,\Delta K,\Delta V)$
\ENDINDENT
\STATE \textbf{end procedure}
\smallskip
\STATE \textbf{procedure} \textsc{DenseBackward}($I,J,\Gamma,\mu$)
\BEGININDENT
 \IF{$|I|\leq b$ and $|J|\leq b$}
  \FORALL{$(i,j)\in I\times J$ sequentially}
   \STATE $S_{ij}\gets q_i k_j^\top/\sqrt d$
   \STATE $a\gets {e}^{S_{ij}-m_i}/\ell_i$
   \STATE $h\gets a(\mathrm dO_i v_j^\top-D_i)$
   \IF{$\mu\in\{\mathrm{all},Q\}$}
    \STATE $\Delta Q_i\gets\Delta Q_i+h k_j/\sqrt d$
   \ENDIF
   \IF{$\mu\in\{\mathrm{all},KV\}$}
    \STATE $\Delta K_j\gets\Delta K_j+h q_i/\sqrt d$
    \STATE $\Delta V_j\gets\Delta V_j+a\,\mathrm dO_i$
   \ENDIF
  \ENDFOR
  \STATE \textbf{return}
 \ENDIF
 \STATE Split $I,J$ into $I_1,I_2$ and $J_1,J_2$
 \FORALL{$(a,c)\in\{1,2\}^2$ sequentially}
  \STATE \textsc{DenseBackward}($I_a,J_c,\Gamma,\mu$)
 \ENDFOR
\ENDINDENT
\STATE \textbf{end procedure}
\end{algorithmic}
\end{algorithm}

\begin{samepage}
\begin{lemma}[Backward composition]
\label{lem:backward}
Summing the contributions in Equation~\eqref{eq:pair} over the allowed
pairs gives the gradients of Equation~\eqref{eq:attention}. For a fixed
query $i$, the contributions to $\mathrm dQ_i$ add across disjoint key
intervals. For a fixed key $j$, the contributions to $\mathrm dK_j$
and $\mathrm dV_j$ add across disjoint query intervals. A query with
no allowed key has zero query gradient and contributes nothing to the
key or value gradients.
\end{lemma}
\end{samepage}
\begin{proof}
For a nonempty row, $O_i=\sum_{j\in\Omega_i}a_{ij}v_j$ gives
$D_i=\sum_{j\in\Omega_i}a_{ij}(\mathrm dO_i v_j^\top)$. Applying the
softmax chain rule gives $h_{ij}$ in Equation~\eqref{eq:pair}.
Differentiating the scaled dot product gives the contributions to
$\mathrm dQ_i$ and $\mathrm dK_j$, and differentiating the weighted
sum with respect to $v_j$ gives $a_{ij}\mathrm dO_i$. The forward
pass merges row summaries across key intervals using
Equation~\eqref{eq:merge}. In the backward pass, the four child blocks
cover disjoint sets of pairs and use the final row normalizers, so
their gradient contributions combine by addition. If $\Omega_i$ is
empty, Equation~\eqref{eq:normalize} fixes $O_i=\mathbf 0$ for all
$Q,K,V$ under the given mask. 
\end{proof}

\subsection{Performance Bounds for Sequential Dense Attention}
\label{sec:dense-seq-bounds}

The following theorem gives worst-case bounds on the work, space usage,
and I/O complexity of our sequential algorithms for the forward and
backward passes of dense self-attention (Algorithms~\ref{alg:dense-forward}
and~\ref{alg:dense-backward}).

\begin{theorem}[Sequential complexity of dense self-attention]
\label{thm:dense-sequential}
Let $b=\Theta(1)$ be the fixed leaf side length and assume that
$N/b$ is a power of two. For both the forward and backward passes of
dense self-attention, our sequential algorithms satisfy
\begin{equation}
T_1(N,d)=\Theta(N^2d).
\label{eq:dense-time}
\end{equation}
This holds whether we return partial results from each recursive
call or accumulate them in place. The in-place implementation
of each pass uses $\Theta(Nd)$ space, of which only $\Theta(N)$
is auxiliary.

Suppose the arrays are stored in row-major order and an initially
empty ideal cache holds $M$ words in lines of $B$ words each, where
$M\geq c\max\{B,d^2\}$ for a sufficiently large constant $c$
depending only on $b$.
With a depth-first traversal, each in-place pass incurs
\begin{equation}
\mathcal Q_{\rm dense}(N,d;M,B)
=O\!\left(1+\frac{Nd}{B}+\frac{N^2d^2}{BM}\right)
\label{eq:dense-io}
\end{equation}
cache-line transfers. This bound is asymptotically optimal for
either pass among algorithms that compute all $N^2$ scores from
$Q$ and $K$ by classical dot products during that pass.
\end{theorem}

\begin{proof}
\emph{Work.}
Both passes visit the same recursion tree and spend $\Theta(d)$
time per query--key pair at a leaf. The forward pass updates a row
summary, and the backward pass recomputes the attention weight
and updates all three gradients.

Let $T_1^{\rm ret}(n,d)$ and $T_1^{\rm acc}(n,d)$ denote the work
on a block of side $n$ when we return partial results and when we
accumulate them in place, respectively. In the first case, the parent
spends $\Theta(nd)$ time merging the row summaries or adding the
partial gradients returned by its four children. In the second case,
it passes references to the accumulators to the children and spends
only $\Theta(1)$ time outside the recursive calls. Thus, for $n>b$,
\begin{align}
T_1^{\rm ret}(n,d)
 &=4T_1^{\rm ret}(n/2,d)+\Theta(nd),
 \label{eq:dense-time-recurrence}\\
T_1^{\rm acc}(n,d)
 &=4T_1^{\rm acc}(n/2,d)+\Theta(1),
 \label{eq:fwd-inplace-work-rec}
\end{align}
with a common base case of $\Theta(n^2d)$ for $n\leq b$.
The Master Theorem gives $\Theta(N^2d)$ work in both cases.

The forward pass spends $\Theta(Nd)$ additional time initializing
the summaries and normalizing the output. The backward pass takes
the same time to initialize the gradients and compute
$D_i=\mathrm dO_i O_i^\top$ for all $i$. 

\emph{Space.}
We normalize $U$ in place to obtain $O$ in the forward pass and
accumulate the gradients directly in $\mathrm dQ$, $\mathrm dK$,
and $\mathrm dV$ in the backward pass. The forward pass uses
auxiliary space for $m$ and $\ell$. The backward pass treats
$m$ and $\ell$ as read-only inputs and uses auxiliary space
for $D$.
We reuse $O(b^2)$ temporary words at the leaves. Since only one
child of a call is active at a time, the stack space satisfies
$S_{\rm stack}(n)=S_{\rm stack}(n/2)+\Theta(1)$ for $n>b$ and
$S_{\rm stack}(b)=\Theta(1)$. Hence the stack occupies
$\Theta(1+\log(N/b))$ words, giving
\begin{equation}
\begin{aligned}
S_{\rm aux}&=\Theta(N+b^2+\log(N/b))=\Theta(N),\\
S&=\Theta(Nd)+S_{\rm aux}=\Theta(Nd).
\end{aligned}
\label{eq:dense-space}
\end{equation}

\emph{I/O complexity.}
In either pass, a call on a block $I\times J$ of side $n$ accesses
$Q_I$, $K_J$, $V_J$, and the corresponding rows of $O(1)$ other
arrays. These rows occupy $\Theta(nd)$ words in $O(1)$ contiguous
intervals.
Including temporary storage, the stack space used by the subtree,
and partially occupied cache lines, the subtree fits in cache if
$c_0(nd+b^2+B)\leq M$ for a suitable constant $c_0$.
The largest side length in the recursion satisfying this condition is
$n_M=\Theta(\min\{N,M/d\})$. Only the analysis uses $n_M$.

A depth-first traversal completes all $n^2$ interactions in a
block before leaving it. Once the block fits in cache, we can
retain its rows throughout the call. For a larger block, the parent
incurs $O(1)$ transfers outside the four recursive calls. Including
writebacks, we obtain
\begin{equation}
\mathcal Q(n)\leq
\begin{cases}
c_1(1+nd/B), & n\leq n_M,\\
4\mathcal Q(n/2)+c_2, & n>n_M,
\end{cases}
\label{eq:dense-io-recurrence}
\end{equation}
where $\mathcal Q(n)$ counts transfers for a subtree of side $n$
and $c_1,c_2$ are constants.

Let $\mathcal I_M$ be the set of aligned intervals of length $n_M$
and let $p_M=|\mathcal I_M|=N/n_M$. There are $p_M^2$ blocks of
side $n_M$ and $O(p_M^2)$ ancestors in all. Including the scans outside the
recursion, we obtain
\begin{equation}
\mathcal Q_{\rm dense}
=O\!\left(1+\frac{Nd}{B}
+p_M^2\left(1+\frac{n_Md}{B}\right)\right).
\label{eq:dense-io-intermediate}
\end{equation}
If $n_M=N$, the cost is $O(1+Nd/B)$. Otherwise,
$n_Md=\Theta(M)$ and $B\leq M$, giving
$p_M^2(1+n_Md/B)=O(N^2d^2/(BM))$. This proves
Equation~\eqref{eq:dense-io}. The corresponding number of words
transferred is $O(B+Nd+N^2d^2/M)$.

\emph{I/O optimality.}
We apply the argument of \citet{attention-io} to the computation
of $QK^\top$. The forward pass computes every entry of this product,
and the backward pass recomputes each entry from $Q$ and $K$.

Divide the computation into phases of $\lfloor M/B\rfloor$ transfers
each, except possibly the last. At most $2M$ words are initially
in cache or loaded during a phase. Among the dot products first
completed in the phase, at most $2M$ use a product or partial sum
from an earlier phase, since each such intermediate belongs to just one
dot product. All others require complete query and key rows among
these $2M$ words. There are at most $2M/d$ complete rows of either
matrix. Since $M=\Omega(d^2)$, a phase thus completes at most
$O(M+(M/d)^2)=O((M/d)^2)$ new dot products.

Reading $Q$ costs $\Omega(1+Nd/B)$ transfers. If $M\leq Nd$,
there is at least one full phase, and completing $N^2$ dot products
requires $\Omega((Nd/M)^2)$ phases, giving
$\Omega(N^2d^2/(BM))$ transfers. If $M>Nd$, this bound already
follows from the cost of reading $Q$. Together the two lower bounds
match Equation~\eqref{eq:dense-io}.
\end{proof}

\subsection{Cache Adaptivity of the Sequential Algorithms}
\label{sec:dense-ca}

Theorem~\ref{thm:dense-sequential} gives us an I/O bound even
when the cache size varies during a pass. Let $M(t)$ be the
number of words available in cache after $t$ I/Os. If
$M_*=\min_t M(t)$ satisfies the cache-size assumption of the
theorem, we can simply substitute $M_*$ for $M$ in
Equation~\eqref{eq:dense-io}. A single drop in cache size,
however brief, can then determine the bound for the entire pass.
We show that our sequential algorithms can also take advantage
of the additional space available when the cache grows.

We compare two algorithms on the same sequence of cache sizes
in the cache-adaptive model of \citet{bendercacheadaptive}.
Both start with empty caches. With $c$-fold I/O-speed
augmentation, our algorithm can perform $c$ I/Os in the time
the other algorithm performs one. We do not charge either
algorithm for writebacks forced by a decrease in cache size.
Following \citet{bender2016}, we compare against
\emph{memory-monotone} algorithms, i.e., algorithms that slow
down by at most a constant factor when given more memory.

\begin{theorem}[Cache adaptivity of dense self-attention]
\label{thm:dense-ca}
Let $H=1+\log_2(N/b)$ be the number of levels in the recursion
tree. Retain the assumptions of Theorem~\ref{thm:dense-sequential}
except that the cache size may now vary subject to
\begin{equation}
M(t)\geq C\max\{d^2,BH\}\qquad\text{for all }t,
\label{eq:dense-ca-capacity}
\end{equation}
where $C$ is a sufficiently large constant depending only on $b$.
Then the sequential, in-place versions of
Algorithms~\ref{alg:dense-forward} and~\ref{alg:dense-backward}
are optimally cache-adaptive among algorithms that compute all
$N^2$ scores from $Q$ and $K$ by classical dot products during
the pass under consideration.
\end{theorem}

\begin{proof}
Fix either pass and a competing algorithm $A$. We show that
with constant-factor I/O-speed augmentation our algorithm
finishes the pass no later than $A$. We first bound the progress
of each algorithm over an interval of I/Os. We then use the inner
squares of \citet[Lemma~3.1]{bendercacheadaptive} to compare
their progress over the entire pass.

\emph{Progress of $A$.}
Suppose that $A$ starts an interval with $O(W)$ words in cache
and performs $O(W/B)$ I/Os during the interval. We count each
score only when $A$ completes it for the first time. As in the
proof of Theorem~\ref{thm:dense-sequential}, the number of such
scores is at most
\begin{equation}
O\!\left(W+(W/d)^2\right)=O\!\left((W/d)^2\right)
\label{eq:dense-ca-progress}
\end{equation}
for $W=\Omega(d^2)$. Indeed, only $O(W)$ words are in cache
initially or brought in during the interval. Each product or
partial sum carried over from an earlier interval belongs to a
single dot product. For every other score, all coordinates of
both input rows must be among the $O(W)$ words. These words
contain at most $O(W/d)$ complete rows of each of $Q$ and $K$.
This argument allows $A$ to interleave dot products and recompute
intermediate results.

\emph{Progress of our algorithm.}
Consider an interval during which we have at least $W$ words of
cache, where $W\geq (C/2)\max\{d^2,BH\}$. Let $n_W$ be the
largest side length in the recursion for which a block fits in
$W$ words. By the proof of Theorem~\ref{thm:dense-sequential},
$n_W=\Theta(\min\{N,W/d\})$. Only the analysis uses $n_W$.

The interval may begin while we are processing a block of side $n_W$.
Even if we have to reload all its data, we can finish the block
in $O(1+n_Wd/B)$ I/Os. Between two successive blocks at this
level, we visit $O(H)$ ancestors and incur $O(1)$ I/Os per
visit. Since $H=O(W/B)$, from any point in the recursion we
can complete an entire new block of side $n_W$ or finish the
recursion in $O(W/B)$ I/Os. Thus, if the cache grows during a
call, we can apply the same argument to a larger block without
restarting the call.

We must also account for the scans outside the recursion.
The forward pass initializes the summaries and normalizes the
output rows. The backward pass initializes the gradients and
computes $D$. We count one unit of progress per pair processed
and $N/d$ units per word scanned outside the recursion. Thus,
scanning $Nd$ words earns as many units as processing all $N^2$
pairs. Since the scans access $O(Nd)$ words in all, the total
number of units in either pass is at most $KN^2$ for some
constant $K$.

Suppose $W\leq Nd$. Completing a block of side $n_W$ gives us
$\Theta((W/d)^2)$ units of progress, and scanning $W$ words
gives us $WN/d\geq(W/d)^2$ units. A portion of the pass that
does neither can intersect at most two partially processed
blocks at this level, the paths to their ancestors, and parts
of a constant number of scans. It therefore costs $O(W/B)$
I/Os. If $W>Nd$, there are only $O(1)$ blocks at this level,
and the entire remaining pass takes $O(1+Nd/B)$ I/Os.

Thus, in $O(W/B)$ I/Os we either finish the pass or make
$\Omega((W/d)^2)$ units of progress. Repeating the argument
a constant number of times, for any fixed $a>0$ we can choose
a constant $c_a$ such that in $c_a W/B$ I/Os we either finish
the pass or make at least $a(W/d)^2$ units of progress.

\emph{Comparing the two algorithms.}
We measure time in I/Os performed by $A$. Let
$m(t)=\lfloor M(t)/B\rfloor$, $m_*=\lfloor M_*/B\rfloor$, and
\[
u(0)=m_*,\qquad u(t+1)=\min\{m(t+1),u(t)+1\}.
\]
Since $A$ starts with an empty cache and each I/O brings in at
most one line, $A$ can have at most $u(t)$ lines in cache at
time $t$. Our algorithm has at least $u(t)$ lines available.

We divide the execution into consecutive intervals so that
during an interval of length $h$ we have at least $h$ cache
lines available. Starting at $t_1=0$, choose the largest integer
$h_r$ such that $u(t)\geq h_r$ for $t_r\leq t<t_r+h_r$, and
set $t_{r+1}=t_r+h_r$. These intervals define the inner squares
of $u$. We have $h_1=m_*$ and $h_r\geq m_*$ for every $r$.
The number of words $W_r=Bh_r$ available throughout interval
$r$ satisfies $W_r\geq Bm_*\geq M_*/2$. Thus, by
Equation~\eqref{eq:dense-ca-capacity}, we can use $W=W_r$ in
our analysis of the progress of either pass.

We can bound the progress of $A$ in interval $r+1$ in terms
of the space available to us in interval $r$. By the maximality
of $h_r$, some $t$ with $t_r\leq t\leq t_{r+1}$ satisfies
$u(t)\leq h_r$. Since $u$ increases by at most one per step,
\[
h_{r+1}\leq u(t_{r+1})\leq 2h_r.
\]
Thus, $A$ starts interval $r+1$ with at most $2W_r$ words
and performs at most $2W_r/B$ I/Os in that interval. By
Equation~\eqref{eq:dense-ca-progress}, $A$ completes at most
$O((W_r/d)^2)$ new scores in that interval or any prefix of it.

If $A$ finishes during the first interval, reading $Q$ alone
requires at least $\lceil Nd/B\rceil$ I/Os. Hence $W_1\geq Nd$,
and Theorem~\ref{thm:dense-sequential} gives us a bound of
$O(1+Nd/B)$ I/Os using just $W_1$ words. A constant-factor
increase in I/O speed suffices in this case.

Otherwise, let $\mathcal R$ be the set of indices of the intervals
completed by
the time $A$ finishes. We charge the scores first completed in
interval~1 to that interval and those first completed in each
subsequent interval to the preceding one. This also accounts
for a possibly incomplete last interval. Since $A$ starts with
an empty cache, the first interval itself contributes at most
$O((W_1/d)^2)$ scores. Thus, for some constant $K'$,
\begin{equation}
N^2\leq K'\sum_{r\in\mathcal R}(W_r/d)^2.
\label{eq:dense-ca-charge}
\end{equation}

Choose $a>KK'$ and give our algorithm $c_a$-fold I/O-speed
augmentation. In each completed interval $r$, it can perform
$c_a h_r=c_a W_r/B$ I/Os. If our algorithm were still unfinished
when $A$ finished, it would have made at least
\[
a\sum_{r\in\mathcal R}(W_r/d)^2
\geq (a/K')N^2>KN^2
\]
units of progress. This exceeds the total for the entire pass,
a contradiction. Taking the larger of the two constant speed
augmentations proves the theorem.
\end{proof}

\subsection{Parallelization}
\label{sec:dense-parallel}

We give two parallel versions of our algorithms for dense
self-attention and a hybrid of the two. All three versions
avoid race conditions and preserve the $\Theta(N^2d)$ work
of each pass. \textsc{ParAttentionShared} processes the four
children of a block in two successive batches so that
concurrent calls update disjoint rows. By giving each child
a private buffer, \textsc{ParAttentionPrivate} allows all
four children to run concurrently. \textsc{ParAttentionHybrid}
uses private buffers for a prescribed number of levels and
then switches to shared buffers to exploit parallelism within
each remaining block. Table~\ref{tab:dense-parallel}
summarizes the bounds.

To see how a race can arise, consider the four children of a call on
$I\times J$. The calls on $I_1\times J_1$ and $I_1\times J_2$ update
the same row summaries in the forward pass and the same query
gradients in the backward pass. Assigning disjoint query intervals
to concurrent calls suffices for the forward pass. In the backward
pass, however, the calls on $I_1\times J_1$ and $I_2\times J_1$
can still update the gradients of the same keys and values in $J_1$.

In Algorithms~\ref{alg:owned}, \ref{alg:private}, and~\ref{alg:hybrid},
$Y$ denotes the row summaries in the forward pass and the gradient accumulators
$(\Delta Q,\Delta K,\Delta V)$ in the backward pass. We pass arrays
by reference and omit read-only inputs from the parameter lists.
After the forward recursion returns, we normalize the completed
rows in parallel and save $m$ and $\ell$. Before the backward
recursion begins, we compute $D_i=\mathrm dO_i O_i^\top$ in
parallel for all $i\in[N]$. The recursive procedure
\textsc{DenseBackward} uses $D$ and the saved normalizers for the
complete rows. It accumulates contributions to $\Delta Q$ in
mode $Q$, to $\Delta K$ and $\Delta V$ in mode $KV$, and to all
three matrices in mode $\mathrm{all}$.

\para{Parallelization with shared buffers}
In \textsc{ParAttentionShared} (Algorithm~\ref{alg:owned}), we
group the four child calls into two successive batches based on
the rows they update. The two calls in each batch run in parallel.

In the forward pass, we initialize each summary to
$(-\infty,0,\mathbf 0)$ and call \textsc{ParAttentionShared} on
$[N]\times[N]$ in mode $F$. In batch $c\in\{1,2\}$, we process
$I_1\times J_c$ and $I_2\times J_c$ in parallel. The two calls read
the same keys and values and update disjoint sets of summaries.
We wait for both calls in the first batch to finish before starting
the second batch.

\begin{algorithm}[t]
\small
\caption{Dense self-attention with shared buffers}
\label{alg:owned}
\begin{algorithmic}[1]
\STATE \textbf{procedure} \textsc{ParAttentionShared}($I,J,\mu,Y$)
\BEGININDENT
 \IF{$|I|\leq b$ and $|J|\leq b$}
  \IF{$\mu=F$}
   \STATE \textsc{DenseForward}($I,J,Y$)
  \ELSE
   \STATE \textsc{DenseBackward}($I,J,Y,\mu$)
  \ENDIF
  \STATE \textbf{return}
 \ENDIF
 \STATE Bisect $I$ into $I_1,I_2$ and $J$ into $J_1,J_2$
 \IF{$\mu\in\{F,Q\}$}
  \FOR{$c=1,2$ in order}
   \STATE \textbf{spawn} \textsc{ParAttentionShared}($I_1,J_c,\mu,Y$)
   \STATE \phantom{\textbf{spawn}} \textsc{ParAttentionShared}($I_2,J_c,\mu,Y$)
   \STATE \textbf{sync}
  \ENDFOR
 \ELSE
  \FOR{$a=1,2$ in order}
   \STATE \textbf{spawn} \textsc{ParAttentionShared}($I_a,J_1,\mu,Y$)
   \STATE \phantom{\textbf{spawn}} \textsc{ParAttentionShared}($I_a,J_2,\mu,Y$)
   \STATE \textbf{sync}
  \ENDFOR
 \ENDIF
\ENDINDENT
\STATE \textbf{end procedure}
\end{algorithmic}
\end{algorithm}

In the backward pass, we initialize all three gradient matrices to
zero and traverse the recursion tree twice. In the first traversal
(mode $Q$), we update only $\Delta Q$ and use the same batches as
in the forward pass. In the second traversal (mode $KV$), we update
only $\Delta K$ and $\Delta V$. In batch $a\in\{1,2\}$, we
process $I_a\times J_1$ and $I_a\times J_2$ in parallel. The two calls
read the same queries and update disjoint rows of $\Delta K$
and $\Delta V$. We recompute $S_{ij}$, $a_{ij}$, and $h_{ij}$ on the
second visit to $(i,j)$, increasing the work by only a constant factor.

The descendants of the two calls in a batch also update disjoint
rows. The \textbf{sync} at the end of each batch prevents
overlap between batches. Thus no two calls can update the same
row concurrently. Each traversal visits every pair once, and
the two backward traversals together compute each gradient
contribution exactly once.

\para{Parallelization with private buffers}
In \textsc{ParAttentionPrivate} (Algorithm~\ref{alg:private}),
all four children of a call can run concurrently. The child for $I_a\times J_c$ writes
its partial results to its own buffer $Y_{ac}$. The parent
waits for all four children to finish, combines their results
into $Y$ in parallel, and releases the four buffers.

In the forward pass, let $\Sigma_i^{ac}$ denote the summary of
the keys in $J_c$ for query $i\in I_a$. The parent computes
\begin{equation}
\Sigma_i=\MergeSummary(\Sigma_i^{a1},\Sigma_i^{a2}),
\qquad i\in I_a .
\label{eq:dense-parallel-summary}
\end{equation}
We compute the maximum and the two rescaling factors once per row
before combining the $d$ coordinates of its numerator in parallel.

In the backward pass, each child computes all three partial gradients
in a single traversal. The parent adds the query gradients across
the two key intervals and the key and value gradients across the
two query intervals. For $a,c\in\{1,2\}$, we obtain
\begin{equation}
\begin{aligned}
\Delta Q_{I_a} &= \Delta Q^{a1}+\Delta Q^{a2},\\
\Delta K_{J_c} &= \Delta K^{1c}+\Delta K^{2c},\\
\Delta V_{J_c} &= \Delta V^{1c}+\Delta V^{2c}.
\end{aligned}
\label{eq:private-merge}
\end{equation}

We limit the space used by private buffers by giving the root
a task budget $r=4^k\leq(N/b)^2$. We choose $r$ independently
of the number $p$ of processors. Let $q$ denote the budget of
the current call. We call \textsc{ParAttentionPrivate} on
$[N]\times[N]$ with $q=r$. A call with $q>1$ gives $q/4$ to
each child. At depth $k$, each of the $r$ calls has budget one
and a block of side $s=N/\sqrt r$. It initializes its buffer
in parallel and processes the block sequentially.

\begin{algorithm}[t]
\small
\caption{Dense self-attention with private buffers}
\label{alg:private}
\begin{algorithmic}[1]
\STATE \textbf{procedure} \textsc{ParAttentionPrivate}($I,J,q,\mathrm{pass},Y$)
\BEGININDENT
 \IF{$q=1$}
  \IF{$\mathrm{pass}=\mathrm{forward}$}
   \STATE Set each summary in $Y$ to $(-\infty,0,\mathbf 0)$ in parallel
   \STATE \textsc{DenseForward}($I,J,Y$)
  \ELSE
   \STATE Set all three gradients in $Y$ to zero in parallel
   \STATE \textsc{DenseBackward}($I,J,Y,\mathrm{all}$)
  \ENDIF
  \STATE \textbf{return}
 \ENDIF
 \STATE Bisect $I$ into $I_1,I_2$ and $J$ into $J_1,J_2$
 \STATE Allocate private buffers $Y_{11},Y_{12},Y_{21},Y_{22}$
 \STATE \textbf{spawn} \textsc{ParAttentionPrivate}($I_1,J_1,q/4,\mathrm{pass},Y_{11}$)
 \STATE \textbf{spawn} \textsc{ParAttentionPrivate}($I_1,J_2,q/4,\mathrm{pass},Y_{12}$)
 \STATE \textbf{spawn} \textsc{ParAttentionPrivate}($I_2,J_1,q/4,\mathrm{pass},Y_{21}$)
 \STATE \phantom{\textbf{spawn}} \textsc{ParAttentionPrivate}($I_2,J_2,q/4,\mathrm{pass},Y_{22}$)
 \STATE \textbf{sync}
 \IF{$\mathrm{pass}=\mathrm{forward}$}
  \STATE Compute the summaries in $Y$ by~\eqref{eq:dense-parallel-summary} in parallel
 \ELSE
  \STATE Compute the gradients in $Y$ by~\eqref{eq:private-merge} in parallel
 \ENDIF
 \STATE Release $Y_{11},Y_{12},Y_{21}$, and $Y_{22}$
\ENDINDENT
\STATE \textbf{end procedure}
\end{algorithmic}
\end{algorithm}

\para{The hybrid version}
When $r<p$, the $r$ sequential calls at depth $k$ can keep
at most $r$ of the $p$ processors busy. We can use the
remaining processors by exploiting parallelism within these
blocks without allocating additional private buffers.

We invoke \textsc{ParAttentionHybrid} (Algorithm~\ref{alg:hybrid})
on $[N]\times[N]$ with $q=r$. The algorithm proceeds as in
\textsc{ParAttentionPrivate} until $q=1$. It then uses
\textsc{ParAttentionShared} to process the current block
$I\times J$. The buffer $Y$ is private to this block and
shared by all its descendants.

\begin{algorithm}[t]
\small
\caption{The hybrid algorithm for dense self-attention}
\label{alg:hybrid}
\begin{algorithmic}[1]
\STATE \textbf{procedure} \textsc{ParAttentionHybrid}($I,J,q,\mathrm{pass},Y$)
\BEGININDENT
 \IF{$q=1$}
  \IF{$\mathrm{pass}=\mathrm{forward}$}
   \STATE Set each summary in $Y$ to $(-\infty,0,\mathbf 0)$ in parallel
   \STATE \textsc{ParAttentionShared}($I,J,F,Y$)
  \ELSE
   \STATE Set all three gradients in $Y$ to zero in parallel
   \STATE \textsc{ParAttentionShared}($I,J,Q,Y$)
   \STATE \textsc{ParAttentionShared}($I,J,KV,Y$)
  \ENDIF
  \STATE \textbf{return}
 \ENDIF
 \STATE Bisect $I$ into $I_1,I_2$ and $J$ into $J_1,J_2$
 \STATE Allocate private buffers $Y_{11},Y_{12},Y_{21},Y_{22}$
 \STATE \textbf{spawn} \textsc{ParAttentionHybrid}($I_1,J_1,q/4,\mathrm{pass},Y_{11}$)
 \STATE \textbf{spawn} \textsc{ParAttentionHybrid}($I_1,J_2,q/4,\mathrm{pass},Y_{12}$)
 \STATE \textbf{spawn} \textsc{ParAttentionHybrid}($I_2,J_1,q/4,\mathrm{pass},Y_{21}$)
 \STATE \phantom{\textbf{spawn}} \textsc{ParAttentionHybrid}($I_2,J_2,q/4,\mathrm{pass},Y_{22}$)
 \STATE \textbf{sync}
 \IF{$\mathrm{pass}=\mathrm{forward}$}
  \STATE Compute the summaries in $Y$ by~\eqref{eq:dense-parallel-summary} in parallel
 \ELSE
  \STATE Compute the gradients in $Y$ by~\eqref{eq:private-merge} in parallel
 \ENDIF
 \STATE Release $Y_{11},Y_{12},Y_{21}$, and $Y_{22}$
\ENDINDENT
\STATE \textbf{end procedure}
\end{algorithmic}
\end{algorithm}

For example, in our experiments (Section~\ref{sec:experimental-details}),
\textsc{ParAttentionHybrid} switches to shared buffers after two
levels on all three machines. This corresponds to $r=4^2=16$ for each
of $p=48$, $80$, and $112$ processors. Several processors
can work on each of the $16$ blocks of side $N/4$.

In the forward pass, each call at depth $k$ returns a summary
of the keys in $J$ for each query in $I$. We normalize only
after the root returns so that the denominator for each query
accounts for all $N$ keys.

In the backward pass, the hybrid version traverses each block
at depth $k$ twice, first in mode $Q$ and then in mode $KV$.
Both traversals use $D_i$, $m_i$, and $\ell_i$ for the
complete row of each query $i\in I$. We recompute $S_{ij}$,
$a_{ij}$, and $h_{ij}$ on the second traversal. Each ancestor
merges the three partial gradients only once.

Algorithms~\ref{alg:private} and~\ref{alg:hybrid} are both
race-free. Distinct calls at depth $k$
write to separate buffers. Within each such call, we either
process the block sequentially or use the two batches of
Algorithm~\ref{alg:owned} at each subdivision. Both choices
give the same partial results in real arithmetic.
Each parent waits for its children, and a single task writes
each entry during the merge. Since the children cover disjoint
sets of pairs, Equation~\eqref{eq:dense-parallel-summary}
combines summaries of disjoint key sets and
Equation~\eqref{eq:private-merge} adds each contribution
exactly once. Induction on the recursion tree now establishes
correctness.

\para{Work, span, and space}
We analyze all three versions in the binary-forking
model~\citep{blelloch2020optimal}. We use nested binary
forks and joins, each with constant overhead. We implement parallel
loops by recursively bisecting their iteration ranges. We parallelize
initialization, merging, and normalization over rows and, within a
row, over coordinates. We compute each $D_i$ and process the $d$
coordinates of a query--key pair sequentially. We assume that
$b=\Theta(1)$ and $N/b$ is a power of two. All logarithms are to
base two.

\begin{table*}[t]
\centering\small
\caption{Worst-case bounds for either pass of dense self-attention.
All versions perform $\Theta(N^2d)$ work. Space includes the
output matrices and is measured in words. The last column gives
the number of cache misses in a sequential depth-first execution.
Here $r=4^k\leq(N/b)^2$ is the root task budget,
$s=N/\sqrt r$, and
$\Lambda_r=(1+\log r)(1+\log(Nd))$.}
\label{tab:dense-parallel}
\renewcommand{\arraystretch}{1.18}
\setlength{\tabcolsep}{5pt}
\begin{tabular*}{\textwidth}{@{\extracolsep{\fill}}llll@{}}
\toprule
Version & Span $T_\infty$ & Space $S$ & Sequential I/O complexity $Q_1$\\
\midrule
Sequential & $\Theta(N^2d)$ & $\Theta(Nd)$
 & $O(1+Nd/B+N^2d^2/(BM))$\\
\textsc{ParAttentionShared} & $\Theta(Nd)$ & $\Theta(Nd)$
 & $O(1+Nd/B+N^2d^2/(BM))$\\
\textsc{ParAttentionPrivate} & $\Theta(s^2d+\Lambda_r)$ & $\Theta(Nd\sqrt r)$
 & $O(r+Nd\sqrt r/B+N^2d^2/(BM))$\\
\textsc{ParAttentionHybrid} & $\Theta(sd+\Lambda_r)$ & $\Theta(Nd\sqrt r)$
 & $O(r+Nd\sqrt r/B+N^2d^2/(BM))$\\
\addlinespace
Private or hybrid, $r=(N/b)^2$ & $\Theta(d+\log N\log(Nd))$ & $\Theta(N^2d)$
 & $O(N^2+N^2d/B)$\\
\bottomrule
\end{tabular*}
\end{table*}

\begin{theorem}[Work, span, and space]
\label{prop:dense-tradeoffs}
\label{thm:dense-parallel-work}
All three parallel versions perform $\Theta(N^2d)$ work per
dense pass. With shared buffers, the span and peak space
usage are both $\Theta(Nd)$. For a budget $r=4^k\leq(N/b)^2$,
the private and hybrid versions have the same worst-case
peak space usage of $\Theta(Nd\sqrt r)$ words. Their spans
are $\Theta(H_r)$ and $\Theta(\widehat H_r)$, respectively,
where
\begin{equation}
\begin{aligned}
\Lambda_r&=(1+\log r)(1+\log(Nd)),\\
H_r&=\frac{N^2d}{r}+\Lambda_r,\qquad
\widehat H_r=\frac{Nd}{\sqrt r}+\Lambda_r.
\end{aligned}
\label{eq:dense-private-span}
\end{equation}
\end{theorem}

\begin{proof}
Initializing or normalizing $N$ rows takes $\Theta(Nd)$ work and
$O(1+\log(Nd))$ span. Computing $D$ takes $\Theta(Nd)$
work and $\Theta(d+\log N)$ span. These operations use $O(Nd)$
space, including the storage for the parallel loops.

\emph{Shared buffers.}
Consider one traversal of a block of side $n$. All four children
contribute to the work. A longest dependence path passes through
one child in each of the two successive batches. Hence, for $n>b$,
\begin{equation}
\begin{aligned}
T_1(n)&=4T_1(n/2)+\Theta(1),\\
T_\infty(n)&=2T_\infty(n/2)+\Theta(1).
\end{aligned}
\label{eq:dense-shared}
\end{equation}
At a leaf, both the work and the span are $\Theta(b^2d)$.
There are $(N/b)^2$ leaves in all and $N/b$ leaves on a longest
path. Thus a traversal takes $\Theta(N^2d)$ work and has
$\Theta(Nd)$ span. The two successive traversals in the backward
pass preserve both bounds.

At most two children of a call are active at a time. If we reuse
the space for completed calls, at most $2^t$ constant-size call
records are needed at depth $t$. Summing over all depths gives
$O(N/b)=O(N)$ words. The shared outputs alone occupy $\Theta(Nd)$
words. Even after we account for the parallel loops, the peak
space usage is $\Theta(Nd)$ words.

\emph{Private buffers and the hybrid version.}
The two versions perform the same operations above depth $k$.
A call on a block of side $n$ forks four children and, after
they finish, merges $\Theta(nd)$ entries. The merge takes
$\Theta(nd)$ work and $\Theta(1+\log(nd))$ span using balanced
binary forks over rows and coordinates. We reserve and release
each buffer in constant time using offsets into a preallocated
array and charge separately for initializing its entries. Thus,
for $q>1$, both versions satisfy
\begin{equation}
\begin{aligned}
T_1(n,q)&=4T_1(n/2,q/4)+\Theta(nd),\\
T_\infty(n,q)&=T_\infty(n/2,q/4)+\Theta(1+\log(nd)).
\end{aligned}
\label{eq:dense-private}
\end{equation}

The two versions differ in the span of a call with $q=1$.
Such a call processes a block of side $s=N/\sqrt r$.
The sequential recursion in \textsc{ParAttentionPrivate}
takes $\Theta(s^2d)$ work and span. In the hybrid version,
the shared-buffer bounds with $s$ in place of $N$ give
$\Theta(s^2d)$ work and $\Theta(sd)$ span, even with two
backward traversals. Initializing the buffer takes
$\Theta(sd)$ work and $O(1+\log(sd))$ span and preserves
these bounds.

In either version, the $r$ calls at depth $k$ together
perform $\Theta(rs^2d)=\Theta(N^2d)$ work. At depth $t\leq k$,
each of the $4^t$ calls has a buffer of $\Theta(Nd/2^t)$
words. Summing over these levels gives
\begin{equation}
\sum_{t=0}^k 4^t\,\Theta\!\left(\frac{Nd}{2^t}\right)
=\Theta(Nd\,2^k)=\Theta(Nd\sqrt r).
\label{eq:dense-buffer-volume}
\end{equation}
This sum bounds the work of initializing and merging the
buffers, which is $O(N^2d)$ since $\sqrt r\leq N/b$.

The same sum bounds the peak space usage in both versions.
Each call at depth $k$ uses $O(sd)$ space, including the
records for parallel initialization. In the hybrid version,
the shared-buffer recursion needs only $O(s)$ additional
records per call at this depth. At earlier levels the
parallel merges use space linear in the buffer sizes.
All $r$ buffers at depth $k$ can be in use simultaneously.
They occupy $\Theta(rsd)=\Theta(Nd\sqrt r)$ words, giving
the matching lower bound.

A longest dependence path passes through one call at depth
$k$ and one merge at each preceding level. The sum of the
merge spans is proportional to
\[
\sum_{t=0}^{k-1}(1+\log(Nd)-t)
=k(1+\log(Nd))-\frac{k(k-1)}2.
\]
For $k>0$, this sum is $\Theta(\Lambda_r)$ since
$k=\log_4 r\leq\log N$. For $k=0$ there are no merges and
$\Lambda_1=O(Nd)$. Adding the span of the call at depth $k$
gives $\Theta(H_r)$ and $\Theta(\widehat H_r)$, respectively.
The operations outside the recursion preserve these bounds
since $s^2d\geq sd\geq d$ and $\Lambda_r\geq 1+\log N$.
\end{proof}

\para{Trading space for parallelism}
By Theorem~\ref{thm:dense-parallel-work}, the shared version
has parallelism $T_1/T_\infty=\Theta(N)$. For the private
and hybrid versions, respectively, we obtain
\[
\Theta\!\left(\min\left\{r,\frac{N^2d}{\Lambda_r}\right\}\right)
\quad\text{and}\quad
\Theta\!\left(\min\left\{N\sqrt r,\frac{N^2d}{\Lambda_r}\right\}\right).
\]
For the same budget $r$, the hybrid version reduces the
contribution of a block at depth $k$ to the span from
$\Theta(s^2d)$ to $\Theta(sd)$ without increasing the
asymptotic space usage. For $r=1$, the hybrid version reduces to
\textsc{ParAttentionShared}. At the other extreme,
$r=(N/b)^2$, both versions have $\Theta(d+\log N\log(Nd))$
span and use $\Theta(N^2d)$ space.

For fixed $d$, the hybrid version can save a factor of
$\Theta(\log N)$ in space for a target span of
$\Theta(\log^2 N)$. To see this, observe that the space
usage of either version is $\Theta(N^2/s)$. To achieve
the target span, \textsc{ParAttentionPrivate} requires
$s=O(\log N)$, whereas \textsc{ParAttentionHybrid} allows
$s=O(\log^2 N)$. Choosing $s=\Theta(\log N)$ and
$s=\Theta(\log^2 N)$, respectively, gives
$\Lambda_r=\Theta(\log^2 N)$ in both cases. Thus the
private version needs $\Theta(N^2/\log N)$ space, while
the hybrid version achieves the same span with
$r=\Theta(N^2/\log^4 N)$ and $\Theta(N^2/\log^2 N)$ space.
Rounding each budget to a power of four preserves these
bounds.

\para{Sequential I/O complexity}
Let $Q_1$ denote the number of cache misses incurred in a
sequential depth-first execution of a parallel algorithm.
We execute each spawned call before continuing with its
parent. In particular, we retain the budget $r$ of the
private and hybrid versions and charge for initializing
and merging all private buffers.

We assume an initially empty ideal cache of $M$ words with
$B$ words per line, where $M\geq c_0\max\{B,d^2\}$ for a
sufficiently large constant $c_0$ depending only on $b$.
We store matrices in row-major order and each buffer in a
constant number of contiguous arrays. Counting dirty
writebacks changes the bounds by at most a constant factor.

\begin{theorem}[Sequential I/O complexity]
\label{thm:dense-parallel-serial-io}
For either dense pass of version
$X\in\{\mathrm{shared},\mathrm{private},\mathrm{hybrid}\}$,
we have $Q_1^X(M)=O(C_X(M))$, where
\begin{equation}
\begin{aligned}
C_{\rm shared}(M)&=1+\frac{Nd}{B}+\frac{N^2d^2}{BM},\\
C_{\rm private}(M)&=r+\frac{Nd\sqrt r}{B}+\frac{N^2d^2}{BM},\\
C_{\rm hybrid}(M)&=C_{\rm private}(M).
\end{aligned}
\label{eq:dense-serial-io}
\end{equation}
\end{theorem}

\begin{proof}
Each initialization, normalization, or merge of $n$ rows takes
$O(1+nd/B)$ misses in depth-first order. The same holds for
computing $D$ for $n$ rows. Indeed, each operation scans a constant
number of contiguous arrays. We store the constant-size records of
each binary loop tree in preorder so that the records of a subtree
are contiguous. For $d\leq B$, stop the analysis at subtrees of
$\Theta(B/d)$ rows, or at the root if it has fewer rows. Their data
and records fit in $O(1)$ cache lines per subtree. There are
$O(1+nd/B)$ such subtrees and ancestors in all. For $d>B$, the
same argument applied to $\Theta(B)$ coordinates at a time gives
$O(d/B)$ misses per row. A sequential dot product also scans its
two rows in $O(d/B)$ misses in this case.

\emph{Shared buffers.}
A call on a block of side $n$ accesses $\Theta(nd)$ words in a
constant number of contiguous intervals. In modes $F$ and $Q$ we
can use one call record per query interval and in mode $KV$ one
per key interval. The two batches reuse these records. Storing them
in preorder in the binary tree of the corresponding intervals keeps
the $O(n)$ records of the call and its descendants contiguous.

Allowing $O(B)$ words for partially occupied lines, the block
fits if $c_1(nd+B)\leq M$ for a suitable constant $c_1$. Thus the
largest recursive side satisfying this inequality is
$n_M=\Theta(\min\{N,M/d\})$. Only the analysis uses $n_M$.
A depth-first execution completes each such block with
$O(1+n_Md/B)$ misses. There are $(N/n_M)^2$ such blocks and
$O((N/n_M)^2)$ ancestors, each of which incurs $O(1)$ misses
outside its children. Thus the cost of one traversal is
\[
O\!\left(\left(\frac{N}{n_M}\right)^2
           \left(1+\frac{n_Md}{B}\right)\right).
\]
If $n_M=N$, this is $O(1+Nd/B)$. Otherwise, $n_Md=\Theta(M)$,
and the bound reduces to $O(N^2d^2/(BM))$ since $B\leq M$.
The initial and final scans and the second backward traversal
preserve the bound.

\emph{Private buffers and the hybrid version.}
The preceding bound applies to each of the $r$ blocks at
depth $k$ with $s=N/\sqrt r$ in place of $N$. The private
version accesses the same rows as the shared version and
uses only $O(1+\log s)$ stack words. The hybrid version
calls \textsc{ParAttentionShared} once in the forward pass
and twice in the backward pass.

For an upper bound, we may assume that the cache is empty
at the start of each call. Including initialization of the
$r$ buffers, these calls together incur
\[
\begin{aligned}
& O\!\left(r\left(1+\frac{sd}{B}+\frac{s^2d^2}{BM}\right)\right)\\
&\qquad=O\!\left(r+\frac{Nd\sqrt r}{B}+\frac{N^2d^2}{BM}\right)
\end{aligned}
\]
misses. The merges at the preceding levels are identical in
the two versions. They incur
\[
O\!\left(\sum_{t=0}^{k-1}4^t
             \left(1+\frac{Nd}{2^tB}\right)\right)
=O\!\left(r+\frac{Nd\sqrt r}{B}\right)
\]
additional misses, including $O(1)$ per call for the call records.
The scans outside the recursion cost $O(1+Nd/B)$ misses and are
covered by the same bound. At $r=(N/b)^2$, this gives
$O(N^2+N^2d/B)$ misses since $d\leq M$.
\end{proof}

All three versions have the same asymptotic sequential I/O
upper bound if the blocks at depth $k$ are sufficiently
large. Indeed, if $s=N/\sqrt r\geq M/d$, then
\[
r\leq\frac{N^2d^2}{M^2}\leq\frac{N^2d^2}{BM}
\quad\text{and}\quad
\frac{Nd\sqrt r}{B}\leq\frac{N^2d^2}{BM}.
\]
Hence the cost of accessing the private buffers is absorbed
by the last term of $C_{\rm shared}(M)$. We use $M$ and $B$
only in the analysis. All three versions are cache oblivious.

\para{Parallel I/O complexity}
We consider each of the three versions on machines with
private caches and on machines with a shared cache.
The choice of buffers is independent of the cache
organization. Let $Q_p^X$ denote the total number of
cache misses incurred by version $X$ on $p$ processors.
We use the same memory layout in the sequential
and parallel executions and assume constant costs for cache
misses and steals.

\begin{theorem}[Private caches]
\label{thm:dense-private-caches}
Suppose each processor has a private ideal cache satisfying
the assumptions of Theorem~\ref{thm:dense-parallel-serial-io}.
Under randomized work stealing with noninterfering caches,
the expected number of cache misses in either dense pass
satisfies
\begin{equation}
\begin{aligned}
\mathbb E[Q_p^{\rm shared}]
 &=O\!\left(C_{\rm shared}(M)+\frac{pM}{B}Nd\right),\\
\mathbb E[Q_p^{\rm private}]
 &=O\!\left(C_{\rm private}(M)+\frac{pM}{B}H_r\right),\\
\mathbb E[Q_p^{\rm hybrid}]
 &=O\!\left(C_{\rm hybrid}(M)+\frac{pM}{B}\widehat H_r\right).
\end{aligned}
\label{eq:dense-parallel-private-cache}
\end{equation}
For a fixed input, the expectation is over the random choices
of the scheduler.
\end{theorem}

\begin{proof}
In all three versions, each call waits for all its children
to finish before returning. The parallel loops also use
nested binary forks and joins. Hence all three computations
are fully strict. If $R$ denotes the number of successful
steals, then $\mathbb E[R]=O(p T_\infty)$%
~\citep{work-stealing,steal-locality}.

By the work-stealing analysis of \citet{steal-locality}, the
sequential execution can be split into $1+O(R)$ contiguous pieces.
One processor executes each piece consecutively in the same order
as in the sequential execution. The noninterference assumption
excludes evictions and invalidations caused by other processors
during a piece. In particular, the bound excludes misses due to
false sharing.

The first piece starts with an empty cache in both executions.
Each subsequent piece incurs at most $M/B$ additional misses.
To see this, consider the lines in the sequential cache at the
start of the piece. We can simulate the sequential replacement
decisions, fetching each of these lines, if missing, on its first
use before its scheduled eviction. This costs at most one extra
miss per line, and there are at most $M/B$ lines. Ideal replacement
can only improve on this simulation. Thus
\[
\mathbb E[Q_p]
=O\!\left(Q_1+\frac{M}{B}p T_\infty\right).
\]
Substituting the bounds from Theorems~\ref{thm:dense-parallel-work}
and~\ref{thm:dense-parallel-serial-io} proves the result.
\end{proof}

\begin{theorem}[Shared cache]
\label{thm:dense-shared-cache}
Let $M_1$ and $M_p$ be the capacities in words of
the sequential and shared ideal caches, respectively, each
with $B$ words per line. Assume that $M_1$ satisfies the
conditions of Theorem~\ref{thm:dense-parallel-serial-io}.
For either dense pass of each version $X$, there exists
a greedy parallel depth-first schedule for which
\begin{equation}
Q_p^{X}(M_p)\leq Q_1^{X}(M_1)=O(C_X(M_1))
\label{eq:dense-parallel-shared-cache}
\end{equation}
provided that, for a sufficiently large constant $c$,
\begin{equation}
M_p\geq M_1+cB(p-1)
\begin{cases}
Nd, & X=\mathrm{shared},\\
H_r, & X=\mathrm{private},\\
\widehat H_r, & X=\mathrm{hybrid}.
\end{cases}
\label{eq:dense-parallel-shared-capacity}
\end{equation}
\end{theorem}

\begin{proof}
We use the parallel depth-first schedule of \citet{shared-cache}.
Order the operations by their sequential depth-first execution.
We split each constant-time operation into $O(1)$ unit steps so
that each step accesses at most one cache line. At each parallel
step, we execute the first $p$ ready operations in the
sequential order, or all ready operations if fewer are available.
We order simultaneous accesses by the same rule.

Fix a point before completion and let $j$ be the index of the
first unfinished operation in the sequential order. We claim that
only $O((p-1)T_\infty)$ operations with indices greater
than $j$ have finished. Let $\mathcal P$ consist of the first $j$
operations. All predecessors of operations in $\mathcal P$ also
belong to $\mathcal P$. In each step up to this point in which
we execute an operation outside $\mathcal P$, the priority rule
ensures that we also execute every ready operation in $\mathcal P$.
Since $\mathcal P$ is still unfinished, each such step shortens
its longest remaining path by at least one and executes at most
$p-1$ operations outside $\mathcal P$. There can be only
$O(T_\infty)$ such steps, proving the claim.

Group the sequential accesses to each cache line according to the
miss that brought it into cache. In the parallel execution, retain
the line from the first to the last access of each such group in
parallel order. Each group then incurs at most one miss. Consider
a group with both completed and unfinished accesses. If the group
has an access among the first $j-1$ operations, its line is still
in the sequential cache after this prefix, since the group also
has an access at or after $j$. Otherwise, we charge its line to a
completed operation with index greater than $j$. Hence we need at
most $M_1/B$ lines for the first case and $O((p-1)T_\infty)$
for the second. For $p>1$, the latter bound also covers one
extra line for the next access. For $p=1$, the executions
coincide.

The shared ideal cache therefore incurs at most $Q_1$ misses when
$M_p\geq M_1+c'B(p-1)T_\infty$ for a sufficiently
large constant $c'$. Substituting the bounds from
Theorems~\ref{thm:dense-parallel-work}
and~\ref{thm:dense-parallel-serial-io} proves the result.
\end{proof}

For a fixed budget $r$, switching to shared buffers at depth
$k$ leaves the sequential I/O upper bound unchanged. In the
parallel bounds, it replaces $H_r$ by $\widehat H_r$ both in
the additional term for private caches and in the sufficient
capacity of the shared cache. For example, if
$sd\geq\Lambda_r$, then $H_r/\widehat H_r=\Theta(s)$.
If $s^2d\leq\Lambda_r$, the two versions have
asymptotically the same span.

\section{Sparse Self-Attention}
\label{sec:sparsity}

In this section, we show how to exploit structural and numerical
sparsity in both passes of self-attention. We use the same recursive
subdivision and the same scores $S_{ij}=q_i k_j^\top/\sqrt d$
as in dense self-attention. We skip a block if the mask
excludes all its query--key pairs. Even if the mask allows every
pair, zeros in the input matrices may allow us to compute the
contribution of the entire block without evaluating its pairs
individually.

To see why we need to distinguish between the two types of sparsity,
suppose that query $i$ can attend to key $j$ and to $r$ other
positions, each with a zero key and a zero value. Since $e^0=1$,
\[
O_i=\frac{e^{S_{ij}}v_j}{e^{S_{ij}}+r}.
\]
If the mask excluded those $r$ positions, we would have $O_i=v_j$.
Thus, to account for the $r$ positions in the forward pass, we
need only their number, which may vary from query to query. In the
backward pass, however, each of these positions can receive nonzero
key and value gradients.

\subsection{Identifying Sparse Blocks}
\label{sec:block-information}

\para{Structural sparsity}
Let $P$ be the fixed binary mask, and let
$\Omega_i=\{j:P_{ij}=1\}$ be the set of keys to which query $i$
can attend. For a block $X=I\times J$, let
\[
\sigma_X=\sum_{i\in I}|\Omega_i\cap J|,\qquad
\sigma=\sum_{i=1}^N|\Omega_i|.
\]
The block is \emph{empty} if $\sigma_X=0$, \emph{full} if
$\sigma_X=|I||J|$, and \emph{partial} otherwise.

We assume that $P$ is given as a read-only compressed quadtree
following the recursive subdivision of $[N]\times[N]$. Each node
stores $\sigma_X$ and provides constant-time access to each child.
We can infer the counts for all descendants of an empty or a full
block from their dimensions. A partial leaf of side $b=\Theta(1)$
specifies its allowed pairs. Thus, we need not scan an $N\times N$
mask. We charge separately for any conversion to this representation.

\para{Numerical sparsity}
We scan $Q$, $K$, and $V$ once before the recursion. In the backward
pass we also scan $\mathrm dO$. We call row $i$ \emph{active} for
$Q$ if $q_i\ne\mathbf0$, for $KV$ if $k_i\ne\mathbf0$ or
$v_i\ne\mathbf0$, and for $\mathrm dO$ if $\mathrm dO_i\ne\mathbf0$.
All zeros considered in this section are exact.

For each required row type $R\in\{Q,KV,\mathrm dO\}$, let $F_R(t)$
denote the number of active rows among the first $t$ rows, with
$F_R(0)=0$. We compute these prefix sums so that we can determine
the number of active rows in any interval $[l,r]$ in $O(1)$ time as
\[
c_R([l,r])=F_R(r)-F_R(l-1).
\]
Thus, $\bar z_R=F_R(N)$ and $z_R=N-\bar z_R$ count the active
and inactive rows, respectively. The scans take $\Theta(Nd)$ work,
and the prefix sums take $\Theta(N)$ work and space. We pass a
pointer to the current mask node and references to the prefix
arrays to each call. We denote this information by $\mathcal H$.

We can also exploit contiguous runs of zeros in otherwise nonzero rows
by recording their endpoints during the scan. A run in $q_i$ or
$k_j$ lets us omit the corresponding products in $q_i k_j^\top$.
A run in $v_j$ lets us omit the corresponding terms in the forward
numerator. We must still rescale the old numerator if the maximum
changes. In the backward pass, a zero entry can still have a nonzero gradient.

\subsection{Computing the Contribution of a Block}

We skip an empty block $X=I\times J$ in either pass. Otherwise,
for each $i\in I$ the forward pass merges the summary of
$\Omega_i\cap J$ into the summary for $i$. The backward pass
uses the final $m_i$ and $\ell_i$ for \emph{all} of $\Omega_i$.
Thus, if an allowed pair has score zero, its weight is
$a_i^0=e^{-m_i}/\ell_i$. We set $a_i^0=0$ for an empty row.
As before, $D_i=\mathrm dO_i O_i^\top$.

\para{Zero rows of $\mathrm dO$}
If $\mathrm dO_i=\mathbf0$, then $D_i=0$ and
$h_{ij}=a_{ij}(\mathrm dO_i v_j^\top-D_i)=0$ for every
$j\in\Omega_i$. Hence, query $i$ contributes nothing to any of
the three gradients. We can skip the entire block in the backward
pass if $c_{\mathrm dO}(I)=0$. Other queries may still contribute to
$\Delta K_i$ and $\Delta V_i$.

\para{Jointly zero rows of $K$ and $V$}
Suppose first that $X$ is full and $c_{KV}(J)=0$. For each $i\in I$,
all $|J|$ pairs have the same singleton summary $(0,1,\mathbf0)$.
We therefore merge $(0,|J|,\mathbf0)$ into the summary for $i$.

In the backward pass, $k_j=\mathbf0$ makes the contribution to
$\Delta Q_i$ zero, and $v_j=\mathbf0$ gives $h_{ij}=-a_i^0D_i$.
Thus, every $j\in J$ receives the same two contributions from $I$,
\begin{equation}
\begin{aligned}
g_K(I)&=-\frac{1}{\sqrt d}\sum_{i\in I}a_i^0D_iq_i,\\
g_V(I)&=\sum_{i\in I}a_i^0\,\mathrm dO_i.
\end{aligned}
\label{eq:kvaggregate}
\end{equation}
We compute these vectors once and add them to $\Delta K_j$ and
$\Delta V_j$, respectively, for each $j\in J$. Each position
receives exactly one copy of each vector. The backward pass thus
takes $\Theta((|I|+|J|)d)$ work on $X$.

\para{Zero rows of $Q$}
If $q_i=\mathbf0$, then $S_{ij}=0$ for every $j\in\Omega_i$.
Hence, if $\Omega_i\ne\emptyset$, $O_i$ is the arithmetic mean of
the value vectors indexed by $\Omega_i$.
Suppose that $X$ is full and $c_Q(I)=0$. We compute
$g_J=\sum_{j\in J}v_j$ once and merge $(0,|J|,g_J)$ into the
summary for each $i\in I$. This takes $\Theta((|I|+|J|)d)$ work.

A zero query can have a nonzero query gradient. To compute the
contributions to all such gradients in $I$, observe that
\[
\sum_{j\in J}(\mathrm dO_i v_j^\top)k_j
=\mathrm dO_i\left(\sum_{j\in J}v_j^\top k_j\right).
\]
Since the matrix in parentheses is independent of $i$, we compute
it and the sum of the keys only once for all $i\in I$. Let
\begin{equation}
 C_J=\sum_{j\in J}v_j^\top k_j,\qquad
 k_{\Sigma,J}=\sum_{j\in J}k_j.
\label{eq:moments}
\end{equation}
Since $a_{ij}=a_i^0=1/|\Omega_i|$ for $j\in J$, summing the
backward updates over the block gives
\begin{equation}
\begin{aligned}
\Delta Q_i&\mathrel{+}=\frac{a_i^0}{\sqrt d}
 (\mathrm dO_i C_J-D_i k_{\Sigma,J}), && i\in I,\\
\Delta V_j&\mathrel{+}=g_V(I), && j\in J.
\end{aligned}
\label{eq:qaggregate}
\end{equation}
The contribution to $\Delta K_j$ is zero since $q_i=\mathbf0$ for
all $i\in I$. Observe that the weight is $1/|\Omega_i|$ even
when $J$ is a proper subset of $\Omega_i$.

Forming $C_J$ takes $\Theta(|J|d^2)$ work and applying it takes
$\Theta(|I|d^2)$ work. Hence we use Equation~\eqref{eq:qaggregate}
only if
\begin{equation}
 (|I|+|J|)d^2<|I||J|d.
\label{eq:sparse-moment-test}
\end{equation}
Otherwise, we continue the recursion or evaluate the pairs
individually at a leaf. For a square block of side $n$, the test
reduces to $n>2d$.

\para{Partial blocks}
When $X$ is partial, two queries in $I$ may
attend to different subsets of $J$. Similarly, the sums in
Equation~\eqref{eq:kvaggregate} may differ from key to key.

Suppose that $c_{KV}(J)=0$. In the forward pass, we initialize a
counter $t_i$ to zero for each $i\in I$ and increment it once for
each allowed pair $(i,j)$ in $X$. Thus $t_i=|\Omega_i\cap J|$.
For each $t_i>0$, we merge $(0,t_i,\mathbf0)$ into the summary
for $i$. If $\rho_X$ queries have positive counts, the work,
excluding the cost of traversing the mask, is
$\Theta(|I|+\sigma_X+\rho_Xd)$. We count the pairs this way only
when $|I|\leq\sigma_X$. Since $\rho_X\leq\sigma_X$, this condition
bounds the work by $O(\sigma_Xd)$. Alternatively, if $c_Q(I)=0$, we can
merge $(0,1,v_j)$ for each allowed pair $(i,j)$.

In the backward pass we skip pairs with $\mathrm dO_i=\mathbf0$.
For the other allowed pairs, we substitute the zero vectors in
the dense updates as shown in Table~\ref{tab:opportunities}.

\begin{table}[t]
\centering\small
\caption{Contributions of an allowed pair $(i,j)$ with score zero
under the indicated conditions. In both cases the contribution to
$\Delta V_j$ is $a_i^0\,\mathrm dO_i$.}
\label{tab:opportunities}
\setlength{\tabcolsep}{4pt}
\renewcommand{\arraystretch}{1.35}
\begin{tabular}{@{}lll@{}}
\toprule
Condition & To $\Delta Q_i$ & To $\Delta K_j$\\
\midrule
$k_j=v_j=\mathbf0$ & $\mathbf0$ & $-a_i^0 D_iq_i/\sqrt d$\\
$q_i=\mathbf0$ & $a_i^0(\mathrm dO_i v_j^\top-D_i)k_j/\sqrt d$ & $\mathbf0$\\
\bottomrule
\end{tabular}
\end{table}

To enumerate the allowed pairs, we traverse the quadtree in
depth-first order. We skip empty blocks, visit all pairs in a full
block, and read the allowed entries at a partial leaf. We never
store an explicit list of pairs.

\begin{table*}[t]
\centering\small
\caption{Sequential work per pass, including preprocessing and the
dense outputs. Each of the last three cases exploits the indicated
type of zero row alone, without a mask. Here $\bar z_R$ and $z_R$
count active and inactive rows of type $R$, respectively.}
\label{tab:work}
\renewcommand{\arraystretch}{1.12}
\begin{tabular}{@{}lll@{}}
\toprule
Input & Forward pass & Backward pass\\
\midrule
Mask alone & $\Theta(Nd+\sigma d+\nu(P))$ & $\Theta(Nd+\sigma d+\nu(P))$\\
Mask and zero rows & $O(Nd+\sigma d+f(\sigma))$ & $O(Nd+\sigma d+f(\sigma))$\\
\midrule
Jointly zero rows of $K$ and $V$ & $\Theta(Nd+N\bar z_{KV}d)$ & $\Theta(Nd+N\bar z_{KV}d)$\\
Zero rows of $Q$ & $\Theta(Nd+N\bar z_Qd)$ &
 $\Theta(Nd+N\bar z_Qd+\min\{z_QNd,(N+z_Q)d^2\})$\\
Zero rows of $\mathrm dO$ & $\Theta(N^2d)$ & $\Theta(Nd+N\bar z_{\mathrm dO}d)$\\
\bottomrule
\end{tabular}
\end{table*}

\subsection{The Sequential Algorithm}
\label{sec:sparse-sequential}

Algorithm~\ref{alg:sparse} combines the preceding rules. As in
the dense algorithm, $Y$ holds the row summaries, initially
$(-\infty,0,\mathbf0)$, or the gradient accumulators, initially
zero. We omit the read-only inputs from the recursive calls.
The backward pass also receives $O,\mathrm dO,m$, and $\ell$.
If both the query rows and the key and value rows of a full block
are zero, we apply the rule for jointly zero keys and values. Thus
we avoid forming $C_J$ when we already know that it is zero.

\begin{algorithm}[ht!]
\small
\caption{Sequential sparse self-attention}
\label{alg:sparse}
\begin{algorithmic}[1]
\STATE \textbf{procedure} \textsc{SparseAttention}($Q,K,V,P,\mathrm{pass}$)
\BEGININDENT
 \STATE Build the prefix sums and initialize $Y$
 \STATE $\mathcal H\gets$ root of $P$ and references to the prefix sums
 \IF{$\mathrm{pass}=\mathrm{backward}$}
  \STATE Compute $D_i=\mathrm dO_i O_i^\top$ for all $i\in[N]$
 \ENDIF
 \STATE \textsc{SparseVisit}($[N],[N],\mathrm{pass},Y,\mathcal H$)
 \IF{$\mathrm{pass}=\mathrm{forward}$}
  \STATE Normalize the rows and \textbf{return} $(O,m,\ell)$
 \ENDIF
 \STATE \textbf{return} $(\Delta Q,\Delta K,\Delta V)$
\ENDINDENT
\STATE \textbf{end procedure}
\smallskip
\STATE \textbf{procedure} \textsc{SparseVisit}($I,J,\mathrm{pass},Y,\mathcal H$)
\BEGININDENT
 \STATE Read $\sigma_X$ and the row counts for $X=I\times J$
 \IF{$\sigma_X=0$ or (backward and $c_{\mathrm dO}(I)=0$)}
  \STATE \textbf{return}
 \ENDIF
 \IF{$\sigma_X=|I||J|$}
  \IF{$c_{KV}(J)=0$}
   \STATE Merge $(0,|J|,\mathbf0)$ per query or apply~\eqref{eq:kvaggregate}
   \STATE \textbf{return}
  \ENDIF
  \IF{$c_Q(I)=0$ and (forward or~\eqref{eq:sparse-moment-test} holds)}
   \STATE Merge $(0,|J|,g_J)$ per query or apply~\eqref{eq:qaggregate}
   \STATE \textbf{return}
  \ENDIF
  \IF{all required rows are active}
   \STATE Run the dense algorithm on $X$ and \textbf{return}
  \ENDIF
 \ELSE
  \IF{forward and $c_{KV}(J)=0$ and $|I|\leq\sigma_X$}
   \STATE Compute $t_i$ for all $i\in I$
   \STATE Merge $(0,t_i,\mathbf0)$ for each $t_i>0$ and \textbf{return}
  \ENDIF
  \IF{$c_Q(I)=0$ or (backward and $c_{KV}(J)=0$)}
   \STATE For each allowed pair, merge $(0,1,v_j)$ in the
   forward pass or apply Table~\ref{tab:opportunities} in the backward pass
   \STATE \textbf{return}
  \ENDIF
 \ENDIF
 \IF{$|I|=b$}
  \STATE Process the allowed pairs in $X$ and \textbf{return}
 \ENDIF
 \STATE Bisect $I$ into $I_1,I_2$ and $J$ into $J_1,J_2$
 \FORALL{$(a,c)\in\{1,2\}^2$ sequentially}
  \STATE $\mathcal H_{ac}\gets$ child mask node and shared prefix sums
  \STATE \textsc{SparseVisit}($I_a,J_c,\mathrm{pass},Y,\mathcal H_{ac}$)
 \ENDFOR
\ENDINDENT
\STATE \textbf{end procedure}
\end{algorithmic}
\end{algorithm}

In the forward pass we call \textsc{DenseForward}$(I,J,Y)$ on a full block if
$c_Q(I)=|I|$ and $c_{KV}(J)=|J|$. In the backward pass, we call
\textsc{DenseBackward}$(I,J,Y,\mathrm{all})$ if, in addition,
$c_{\mathrm dO}(I)=|I|$. With structural sparsity alone, we omit
the tests for numerical zeros and treat every row as active.

\begin{theorem}[Correctness]
\label{thm:correct}
For any fixed binary mask, Algorithm~\ref{alg:sparse} computes
the exact attention output in the forward pass and the gradients
of the loss with respect to $Q$, $K$, and $V$ in the backward pass,
in real arithmetic.
\end{theorem}
\begin{proof}
We use induction on the side length of $X$. A skipped block has
zero contribution to the pass under consideration. For any other
call that returns without subdividing $X$, the dense algorithm or
the preceding derivations give the contribution of precisely the
allowed pairs in $X$. This includes all leaves.

Otherwise, the four children cover disjoint sets of pairs whose
union is $X$. By the induction hypothesis each child accounts for
its allowed pairs. Their summaries combine over disjoint key sets.
Their gradients add since the children use the same complete-row
normalizers. This proves the claim for $X$.

At the root we normalize each nonempty row. If $\Omega_i=\emptyset$,
then $\ell_i=0$ and we set $O_i=\mathbf0$ without division. This
output is constant under the fixed mask and hence contributes zero
to all gradients.
\end{proof}

\subsection{Work and Space Complexity}
\label{sec:analysis}

The cost of inspecting the mask depends on the distribution of
the allowed pairs. For a full mask, we inspect only the root.
Forbidding just one pair increases the number of nodes inspected
to $\Theta(\log N)$.

Let $\nu(P)$ count the mask nodes inspected when we exploit only
the mask. With both types of sparsity, let $\tau$ count all block
tests, including the nodes visited while enumerating allowed pairs.
Each test takes $O(1)$ time. Let $f(0)=0$ and
$f(x)=x(1+\log_2(N^2/x))$ for $0<x\leq N^2$.

\begin{lemma}[Number of block tests]
\label{lem:visits}
For $m=\min\{\sigma,N^2-\sigma\}$,
\begin{equation}
\nu(P)=O(1+f(m)),\qquad \tau=O(1+f(\sigma)).
\label{eq:visitranges}
\end{equation}
\end{lemma}
\begin{proof}
With the mask alone we inspect the children of a block only if
the block contains both an allowed and a forbidden pair. At depth
$t$ there can be at most $\min\{4^t,m\}$ such blocks. With numerical
sparsity we may subdivide a full block as well, but at most
$\min\{4^t,\sigma\}$ blocks contain an allowed pair. The subtrees
traversed to enumerate allowed pairs are disjoint, and each
subdivision adds at most four child tests.

For $x=m$ or $x=\sigma$ and $x>0$, the sum of $\min\{4^t,x\}$
through depth $\lfloor\log_4 x\rfloor$ is $O(x)$. Each of the
remaining $O(1+\log_2(N^2/x))$ levels contributes at most $x$.
Adding the root test gives both bounds, including the cases
in which the corresponding count is zero.
\end{proof}

The two counts can differ by a factor of $\Theta(N^2)$. Suppose
the mask is full, all $KV$ rows are active, and zero and nonzero
query rows alternate. Every nonleaf query interval contains both
types of rows, forcing the forward pass to visit $\Theta(N^2)$
blocks, although $\nu(P)=1$. If $\mathrm dO=\mathbf0$, the
backward pass stops at the root for any mask, giving $\tau=1$.

Let $\mathcal T$ consist of the blocks on which \textsc{SparseVisit}
does numerical work without calling itself recursively. Let $w(X)$
be this work on block $X$, including any dense computation and
excluding block tests.

\begin{theorem}[Sequential work and space]
\label{thm:work}
Each pass uses $\Theta(Nd)$ space, including the output matrices.
With structural sparsity alone, the work is
$\Theta(Nd+\sigma d+\nu(P))$. With both types of sparsity,
\begin{equation}
T_1=\Theta\!\left(Nd+\tau+\sum_{X\in\mathcal T}w(X)\right).
\label{eq:instance}
\end{equation}
Whether or not we exploit numerical sparsity, the work is
\begin{equation}
T_1=O\!\left(Nd+\sigma d+f(\sigma)\right).
\label{eq:workenvelope}
\end{equation}
\end{theorem}
\begin{proof}
The outputs require $\Theta(Nd)$ work and space even if $\sigma=0$.
All preprocessing takes $O(Nd)$ work. With the mask alone we spend
$\Theta(d)$ work per allowed pair and $\Theta(1)$ per node inspected.
With both types of sparsity, adding the block tests and the
numerical work gives Equation~\eqref{eq:instance}.

We claim that $w(X)=O(\sigma_Xd)$ for every $X\in\mathcal T$.
The claim is immediate for individual pairs and for calls to the
dense algorithm. In a full block, $|I|+|J|\leq 2|I||J|=2\sigma_X$,
and the test in Equation~\eqref{eq:sparse-moment-test} bounds the
work whenever we form $C_J$. In a partial block we initialize
$|I|$ counters only if $|I|\leq\sigma_X$. Since no pair belongs to
two blocks of $\mathcal T$, $\sum_{X\in\mathcal T}\sigma_X\leq\sigma$.
Lemma~\ref{lem:visits} now gives Equation~\eqref{eq:workenvelope}.
For the mask alone the same level sum applies with $x=\sigma$.

We form $C_J$ only for a block of side $n>2d$, so $d^2<nd\leq Nd$.
A depth-first execution reuses this space. The counters, prefix
sums, and stack take $O(N)$ words. Even if we record all runs of
zeros, their endpoints use only $O(Nd)$ words.
\end{proof}

\para{Numerical sparsity without a mask}
When every query can attend to every key, we can sometimes combine
the contributions of zero rows even if they are far apart.
Table~\ref{tab:work} gives the work bounds when we exploit one type
of zero row at a time. We charge $\Theta(d)$ work for each
vector operation that we perform.
The bounds remain upper bounds if we also skip products on known
runs of zeros within rows.

For jointly zero rows of $K$ and $V$, we merge
$(0,z_{KV},\mathbf0)$ into every query summary if $z_{KV}>0$.
In the backward pass we compute Equation~\eqref{eq:kvaggregate}
once for $I=[N]$ and copy the two results to the corresponding
gradient rows. Both passes then recurse only on the active key
positions. Similarly, zero rows of $\mathrm dO$ leave only the
active query positions to be processed in the backward pass.

For zero queries we compute $\sum_{j=1}^N v_j$ once and use its
average for every such query. In the backward pass, we can process
the $z_QN$ pairs directly or use Equations~\eqref{eq:moments}
and~\eqref{eq:qaggregate} with $J=[N]$ and $I$ the set of all
zero queries. The two work estimates are $z_QNd$ and
$(N+z_Q)d^2$, respectively. We choose the smaller one. This
explains the minimum in Table~\ref{tab:work}.

In each case $u$ active rows give rise to $Nu$ pairs. At depth $t$
at most $u$ intervals on the sparse side contain an active row,
and each is paired with at most $2^t$ intervals on the other side.
Thus, the number of block tests is $O(1+\sum_t u2^t)=O(1+Nu)$.
Adding the cost of the initial scans and of processing the zero
rows gives the bounds in the table.

Full proofs of the work and space bounds for these zero rows cases
appear in Appendix \ref{app:zero-row-work}.

\subsection{Sequential I/O Complexity}
\label{sec:sparse-io}

Clustering the allowed pairs in a few blocks allows us to reuse
the same rows for many pairs while the rows reside in cache.
As in the dense case, let $M\geq c\max\{B,d^2\}$ be the cache
size in words for a sufficiently large constant $c$, and let $B$
be the cache line size. The largest recursive block whose rows and
temporary storage fit in cache has side
$n_M=\Theta(\min\{N,M/d\})$. We leave room for a constant number
of lines for the mask. Let $p_M=N/n_M$. Only the analysis uses
$M$ and $B$.

\begin{theorem}[Sequential I/O complexity]
\label{thm:io}
Suppose that we skip empty blocks or inactive rows and evaluate
the remaining pairs individually. Let $r_M$ count the aligned
blocks of side $n_M$ containing at least one remaining pair, and
let $\nu$ count the block tests. For either pass, the number of
cache misses satisfies
\begin{equation}
Q_1=O\!\left(1+\frac{Nd}{B}+\nu+
 r_M\left(1+\frac{n_Md}{B}\right)\right).
\label{eq:sparseio}
\end{equation}

For Algorithm~\ref{alg:sparse} with both types of sparsity, let
$r_M(P)$ count the blocks of side $n_M$ containing an allowed
pair. Let $\mathcal A$ and $\mathcal E$ contain, respectively,
the full blocks aggregated and the partial blocks enumerated
at side lengths $n_X>n_M$. Then
\begin{equation}
\begin{aligned}
Q_1=O\!\bigg(&1+\frac{Nd}{B}+\tau+
 r_M(P)\left(1+\frac{n_Md}{B}\right)\\
 &+\sum_{X\in\mathcal A}\left(1+\frac{n_Xd}{B}\right)
 +\sum_{X\in\mathcal E}w(X)\bigg).
\end{aligned}
\label{eq:sparse-mixed-io}
\end{equation}
\end{theorem}
\begin{proof}
The initial and final scans incur $O(1+Nd/B)$ misses. We charge
$O(1)$ misses per block test. A depth-first traversal completes
all the work on a block of side $n_M$ before moving to another
such block. Since the matrices are stored in row-major order, the
rows of the block occupy $O(1+n_Md/B)$ cache lines. We can retain
these rows while traversing the mask. Counting also the blocks of
side $n_M$ inside a larger call to the dense algorithm gives
Equation~\eqref{eq:sparseio}.

With aggregation, the same argument applies to all blocks reached
at side $n_M$. There are at most $r_M(P)$ such blocks with work to
do. A larger full block processed directly scans its rows a constant
number of times. When forming and applying $C_J$, we keep its $d^2$
entries in cache throughout both scans. Since $d^2<n_Xd$ in this
case, the cost is still $O(1+n_Xd/B)$. For a larger partial block
we charge at most one miss per numerical memory access. These
charges give Equation~\eqref{eq:sparse-mixed-io}.
\end{proof}

\para{Effect of the distribution of allowed pairs}
Each occupied block contains between one and $n_M^2$ allowed pairs.
Hence,
\begin{equation}
\left\lceil\frac{\sigma}{n_M^2}\right\rceil
\leq r_M(P)\leq\min\{\sigma,p_M^2\}.
\label{eq:occupancy}
\end{equation}
Filling one block at a time attains the lower bound. Spreading the
pairs over as many blocks as possible attains the upper bound.
Since different blocks may reuse the same rows, the lower bound on
occupancy need not give a corresponding lower bound on transfers.

If the $\sigma$ allowed pairs are chosen uniformly without
replacement, then
\[
\begin{aligned}
\mathbb E[r_M(P)]&=\Theta(\min\{\sigma,p_M^2\}),\\
\mathbb E[\nu(P)]&=\Theta(1+f(m)).
\end{aligned}
\]
Indeed, the probability that a fixed block is empty is at most
$(1-1/p_M^2)^\sigma\leq e^{-\sigma/p_M^2}$. Summing the occupancy
probabilities over all $p_M^2$ blocks and using
Equation~\eqref{eq:occupancy} gives the first bound.

For the second bound, call the less frequent mask bit the minority
bit, breaking a tie arbitrarily. Consider a nonleaf block of
$s=N^2/4^t$ entries at depth $t$. A designated entry has the
majority bit with probability at least $1/2$. Conditioned on this
event, the probability that one of the other $s-1$ entries has the
minority bit is at least $1-e^{-m(s-1)/(N^2-1)}$. Thus, the expected
number of partial blocks at depth $t$ is $\Omega(\min\{4^t,m\})$.
For fixed $b$, summing over all nonleaf levels and adding the
root test gives $\Omega(1+f(m))$. Lemma~\ref{lem:visits} gives
the matching upper bound.

\subsection{Parallelization}
\label{sec:sparse-parallel}

We extend the three parallel algorithms of
Section~\ref{sec:dense-parallel} to sparse self-attention.
Skipping a block reduces the work, but it can also leave
fewer blocks to process concurrently. The hybrid version
lets us exploit parallelism within the remaining blocks
without allocating more private buffers. How much parallelism
we gain depends on where the recursion stops.

Before subdividing a block $X=I\times J$, we apply the tests of
Algorithm~\ref{alg:sparse}. We skip empty blocks and,
in the backward pass, blocks with $\mathrm dO_I=\mathbf0$. We process a block
\emph{directly} if it is a leaf or is selected for
aggregation or enumeration. In each case we compute its
contribution sequentially. On a full
block with all required rows active, we use the corresponding
dense algorithm with the current mode and any remaining budget.

We scan the inputs in parallel over the rows and compute
prefix sums by recursively bisecting the arrays of row
indicators. Including initialization, normalization, and
the computation of $D$ when needed, these steps take
$\Theta(Nd)$ work and $O(d+\log N)$ span. Let $T_1^{\rm seq}$
be the work of Algorithm~\ref{alg:sparse} with the same tests.

\para{Parallelization with shared buffers}
We use the two batches of \textsc{ParAttentionShared} in
mode $F$ for the forward pass and in modes $Q$ and $KV$
successively for the backward pass. We restrict each update
to the rows assigned to the call in the current mode.
For example, in Equation~\eqref{eq:qaggregate}, we form $C_J$
only in mode $Q$. In mode $KV$, we compute $g_V(I)$ and add
it to the indicated rows of $\Delta V$. Thus, concurrent
calls update disjoint rows even if they stop at different depths.

\begin{theorem}[Shared buffers]
\label{thm:sparse-shared}
Each pass with shared buffers performs $\Theta(T_1^{\rm seq})$
work and uses $\Theta(Nd)$ space. Let $X_0=[N]\times[N]$ and
let $\Psi_\mu(X)$ denote the span of the traversal of block
$X$ in mode $\mu$, excluding initialization and the operations
outside the recursion. Then
\[
\begin{aligned}
T_{\infty,\rm fwd}&=O(d+\log N+\Psi_F(X_0)),\\
T_{\infty,\rm bwd}&=O(d+\log N+\Psi_Q(X_0)+\Psi_{KV}(X_0)).
\end{aligned}
\]
For a skipped block, $\Psi_\mu(X)=\Theta(1)$. For a block
processed directly, $\Psi_\mu(X)$ is its sequential cost in
mode $\mu$, including the block test. Otherwise, let
$X_{ac}=I_a\times J_c$ for $a,c\in\{1,2\}$. Then
\begin{equation}
\begin{aligned}
\Psi_\mu(X)&=\sum_{c=1}^2\max_a\Psi_\mu(X_{ac})
 +\Theta(1),\ \mu\in\{F,Q\},\\
\Psi_{KV}(X)&=\sum_{a=1}^2\max_c\Psi_{KV}(X_{ac})
 +\Theta(1).
\end{aligned}
\label{eq:sparse-batches}
\end{equation}
\end{theorem}
\begin{proof}
Each traversal makes the same decisions as the sequential
algorithm on which blocks to skip, process directly, or
subdivide. The two backward traversals together compute all
three gradients, performing each test and computing each
score at most twice. The calls to the dense algorithm
preserve the work bound. A batch contributes the larger
of its two child spans. Adding the spans of the successive
batches gives Equation~\eqref{eq:sparse-batches}.

A block of side $n$ processed directly uses $O(nd)$ temporary
space since we form $C_J$ only when $n>2d$. Concurrent calls
have disjoint query intervals in modes $F$ and $Q$ and
disjoint key intervals in mode $KV$. Thus, the side lengths
of the blocks being processed directly sum to at most $N$.
At most $2^t$ call records are live at depth $t$, giving
$O(N)$ records in all. The output matrices alone occupy
$\Theta(Nd)$ words.
\end{proof}

\para{Parallelization with private buffers}
As in \textsc{ParAttentionPrivate}, the root task budget
$r=4^k\leq(N/b)^2$ is independent of the number $p$ of
processors. When a call with budget $q>1$ subdivides its
block, we give each child a budget of $q/4$. We test each
child before allocating its buffer. A skipped child supplies
the empty summary or zero gradients without an array.
We do not redistribute its budget. The other children can
run concurrently since each writes to a private buffer.
The parent waits for them before merging their results.
When $q=1$, we complete the recursion sequentially.

\para{The hybrid version}
We proceed as in the private version until a call with
$q=1$ reaches a block $X$ that still requires subdivision.
We then use the \emph{sparse} algorithm with shared buffers
on $X$, continuing to test its descendants for sparsity.
We invoke \textsc{ParAttentionShared} only on full blocks
with all required rows active.

We initialize the buffer for $X$ once and share it among its
descendants. The two batches prevent races within $X$, and
distinct blocks at the switch have separate buffers. In the
forward pass, we return the summaries and normalize only
after the root returns. In the backward pass, we traverse
$X$ first in mode $Q$ and then in mode $KV$. Both traversals
use the same $D_i$ and the normalizers $m_i$ and $\ell_i$
for all keys in $\Omega_i$. Thus, both versions return the
same partial results in real arithmetic.

\para{Work, span, and space}
The private and hybrid versions allocate the same buffers.
Let $\mathcal V_r$ consist of the blocks at depths
$0$ through $k$ that we visit and do not skip, including
those in the dense recursion. Let $\mathcal F_r$ consist of the
blocks in $\mathcal V_r$ that we process directly or that
have budget one. For $X\in\mathcal F_r$, let $t(X)$ denote
its sequential work, including any further mask traversal
and excluding buffer initialization. If $n_X$ is the side length of $X$, let
\[
R_r=d\sum_{X\in\mathcal V_r}n_X,\qquad
L_r=\max_{X\in\mathcal F_r}t(X).
\]
Thus $R_r$ measures the total size of the buffers up to a
constant factor, and $L_r$ is the work of the largest
sequential subproblem in the private version.

For $X\in\mathcal F_r$, let $\psi(X)$ denote the span in the
hybrid version, excluding buffer initialization. A block
is processed either directly or with shared buffers. Thus
\[
\psi(X)=
\begin{cases}
t(X), & \text{direct},\\
\Psi_F(X), & \text{shared, forward},\\
\Psi_Q(X)+\Psi_{KV}(X), & \text{shared, backward}.
\end{cases}
\]
Let $\widehat L_r=\max_{X\in\mathcal F_r}\psi(X)$.
We add the two backward spans for each block before taking
the maximum since distinct blocks can proceed independently.
We take an empty sum or maximum to be zero.

For example, consider a full block of side $s=N/\sqrt r$
at depth $k$ with all required rows active. By
Theorem~\ref{thm:dense-parallel-work}, switching to shared
buffers reduces the contribution of this block to the span
from $\Theta(s^2d)$ to $\Theta(sd)$. A block processed
directly takes the same time in both versions.

\begin{theorem}[Private buffers and the hybrid version]
\label{thm:sparse-private}
For either pass, the private and hybrid versions satisfy
\begin{equation}
\begin{aligned}
T_1&=\Theta(T_1^{\rm seq}+R_r),\qquad S=O(Nd+R_r),\\
R_r&=O\bigl(Nd\min\{\sqrt r,\sqrt{\sigma}\}\bigr).
\end{aligned}
\label{eq:parallel}
\end{equation}
With $\Lambda_r=(1+\log r)(1+\log(Nd))$, their spans satisfy
\[
\begin{aligned}
T_{\infty,\rm private}&=O(d+L_r+\Lambda_r),\\
T_{\infty,\rm hybrid}&=O(d+\widehat L_r+\Lambda_r).
\end{aligned}
\]
We have $\widehat L_r=O(L_r)$ in general and
$\widehat L_r=O(Nd/\sqrt r)$ with structural sparsity alone.
\end{theorem}
\begin{proof}
Each call on $X\in\mathcal V_r$ either initializes its buffer
or merges its children's results. Either operation takes
$\Theta(n_Xd)$ work and $O(1+\log(n_Xd))$ span. Summing the
work gives $\Theta(R_r)$. By Theorem~\ref{thm:sparse-shared}, each
version performs
$\Theta(t(X))$ work on $X\in\mathcal F_r$. Each subdivision adds
only $O(1)$ forks and tests, and the
scans take the same work as in the sequential algorithm. This
proves the work bound. Since span cannot
exceed work, $\widehat L_r=O(L_r)$.

A longest dependence path passes through at most one block
of $\mathcal F_r$ and at most $k=\log_4 r$ merges. Buffer
initialization, forking, and merging along this path take
$O(\Lambda_r)$ span. Adding the span of the computation on
the block and the $O(d+\log N)$ span outside the recursion
proves both span bounds. By Theorem~\ref{thm:sparse-shared},
the hybrid version uses $O(n_Xd)$ space within each block
$X\in\mathcal F_r$. The same holds for the sequential
computation. The call records and the parallel merges also
use space linear in the buffer sizes. Including the outputs
and the initial arrays gives $O(Nd+R_r)$ space.

Each block in $\mathcal V_r$ contains an allowed pair.
Thus, at depth $t$, at most $\min\{4^t,\sigma\}$ disjoint
blocks of side $N/2^t$ belong to $\mathcal V_r$. Hence
\[
R_r\leq Nd\sum_{t=0}^k\min\{2^t,\sigma/2^t\}.
\]
Summing $2^t$ gives $O(\sqrt r)$. For $\sigma>0$, splitting
the sum at $\lfloor\log_4\sigma\rfloor$ and summing the two
geometric series gives $O(\sqrt{\sigma})$. If $\sigma=0$,
we skip the root and $R_r=0$.

With structural sparsity alone, the only blocks we process
directly are leaves. At depth $k$, each remaining block has
side $s=N/\sqrt r$. By Equation~\eqref{eq:sparse-batches},
a longest path in one traversal visits at most two children
per subdivision. It therefore visits $O(s/b)$ leaves and
$O(s/b)$ internal nodes. Each leaf takes $O(d)$ time since
$b=\Theta(1)$. Thus a traversal has $O(sd)$ span. The second
backward traversal changes only the constant factor.
\end{proof}

\para{Effect of sparsity on parallelism}
The $O(Nd/\sqrt r)$ bound on $\widehat L_r$ need not hold
when we exploit numerical sparsity. Suppose $Q=\mathbf0$ and $V$
is dense. With a full mask, we sum the values once at the
root in $\Theta(Nd)$ time. If the mask excludes just one
pair, the root is partial. Algorithm~\ref{alg:sparse} then
enumerates the $N^2-1$ allowed pairs sequentially in the
forward pass. All three versions have $\Theta(N^2d)$ span
on this input. Increasing $r$ does not help since the
recursion stops at the root.

Private buffers can also increase the work on sparse inputs.
For a diagonal mask with all rows active, the sequential work
is $\Theta(Nd)$. With $r=(N/b)^2$, depth $t$ contains $2^t$
diagonal blocks of side $N/2^t$. The private and hybrid
versions thus spend $\Theta(Nd)$ work per level on buffers
and $\Theta(Nd\log N)$ work in all.

\subsection{Parallel I/O Complexity}
\label{sec:parallel-cache}

Let $Q_1$ count cache misses in a sequential depth-first
execution and $Q_p$ the total misses on $p$ processors.
We use the same memory layout and, when applicable, the
same budget $r$ in both executions.

\begin{theorem}[I/O complexity of the parallel algorithms]
\label{thm:sparse-parallel-io}
With shared buffers, the sequential I/O bounds of
Theorem~\ref{thm:io} apply to $Q_1$. For the private and
hybrid versions, let $Q_1(X)$ count the misses incurred by the
version under consideration when processing $X\in\mathcal F_r$
in depth-first order, starting with an empty cache and excluding
buffer initialization. In the hybrid version this includes both
backward traversals whenever we switch to shared buffers.
Then, for either version,
\begin{equation}
Q_1=O\!\left(1+\frac{Nd}{B}+|\mathcal V_r|+
 \frac{R_r}{B}+\sum_{X\in\mathcal F_r}Q_1(X)\right).
\label{eq:sparse-private-io}
\end{equation}

For all three versions under randomized work stealing with
noninterfering private ideal caches of $M$ words each,
\begin{equation}
\mathbb E[Q_p]
=O\!\left(Q_1+\frac{M}{B}pT_\infty\right).
\label{eq:parallel-cache}
\end{equation}
For a shared ideal cache, there is a greedy parallel
depth-first schedule for which
\begin{equation}
Q_p(M_p)\leq Q_1(M_1)
\label{eq:shared-cache}
\end{equation}
provided that
\begin{equation}
M_p\geq M_1+cB(p-1)T_\infty
\label{eq:shared-cache-capacity}
\end{equation}
for a sufficiently large constant $c$. Here $M_1$ is the size of
the sequential cache, $M_p$ is the size of the shared cache,
and $B$ is the line size in words in both cases.
\end{theorem}
\begin{proof}
With shared buffers, the proof of Theorem~\ref{thm:io}
applies to either depth-first order of visiting the children
and hence to both backward traversals.

In the private and hybrid versions, initializing or merging
a buffer for $X$ incurs $O(1+n_Xd/B)$ misses. Summing over
$\mathcal V_r$ gives $O(|\mathcal V_r|+R_r/B)$ misses, including
the child tests. Once we switch to shared buffers, the argument
for the shared version applies within each block. Charging
each block in $\mathcal F_r$ for an initially empty cache and
adding the initial and final scans gives
Equation~\eqref{eq:sparse-private-io}.

All three versions preserve the nesting of forks and joins,
including at the switch to shared buffers. Hence the proofs of
Theorems~\ref{thm:dense-private-caches}
and~\ref{thm:dense-shared-cache} apply with $Q_1$ and
$T_\infty$ for the version under consideration. Under the
same assumptions, we incur $O(pT_\infty)$ steals in expectation
and $O(M/B)$ additional misses per steal%
~\citep{work-stealing,steal-locality}. For the greedy parallel
depth-first schedule,
$O((p-1)T_\infty)$ additional lines suffice in the shared
cache~\citep{shared-cache}.
\end{proof}

\section{Experimental Evaluation}
\label{sec:experimental-details}

In this section, we evaluate our parallel algorithms for dense
and sparse self-attention on three shared-memory multicore systems.
For dense inputs, we compare all three versions with our
CPU implementations of FlashAttention-2~\citep{flashattention2}.
Private buffers allow us to avoid a second traversal in the
backward pass. On Ice Lake, for example, at $N=2^{20}$ and
$d=64$, replacing shared buffers with private buffers reduces
the running time from $58.0$ to $56.6$\,s in the forward pass
and from $174$ to $121$\,s in the backward pass. For sparse
inputs, we study how the amount and distribution of sparsity
affect the speedup over dense attention.

\subsection{Experimental Setup}

\para{Machines and software}
We ran each experiment on one Intel Xeon node of Stampede3
at the Texas Advanced Computing Center~\citep{tacc_stampede3}.
We used one OpenCilk worker per physical core, i.e., $48$
workers on Skylake, $80$ on Ice Lake, and $112$ on Sapphire
Rapids (Table~\ref{tab:architectures} in the Appendix).

We implemented all the algorithms in C\texttt{++} using
Eigen~\citep{eigenweb} for linear algebra and SIMD operations
and OpenCilk~\citep{Schardl2023} for parallelism. On each machine, we
compiled the code with OpenCilk 3.0 (Clang 19.1.7) using
\texttt{-O3} and \texttt{-march=native}. Our code and scripts
are available at \url{https://github.com/TEALab-org/cpu_attention_suite}.

\para{Choice of baseline}
We chose FlashAttention-2 because it exploits parallelism
within a single attention head even for a single sequence. The original
FlashAttention~\citep{flashattention} assigns one GPU thread
block to each head of each sequence. FlashAttention-2 further
parallelizes over query blocks in the forward pass and key
blocks in the backward pass. \citet[Section~4.1]{flashattention2}
reports a speedup of about $2\times$ over FlashAttention on an
NVIDIA A100 GPU. FlashAttention-3 and FlashAttention-4 target
Hopper and Blackwell GPUs, respectively~\citep{flashattention3,flashattention4}.
All comparisons below use our CPU implementations.

\para{Inputs and measurements}
We used $d=64$ throughout, varying $N$ from $2^{12}$ to
$2^{20}$ for dense inputs and fixing $N=2^{18}$ for sparse
inputs. Before imposing sparsity, we generated single-precision
entries uniformly from $[-1,1)$ using a fixed seed.

We report the median time of $10$ runs per pass, with one
untimed warm-up run for $N\leq 2^{18}$. We excluded input
generation from all timings. For the backward pass, we timed
only the computation of the gradients. An untimed forward pass
supplied the output $O$ and the log normalizers $L_i=m_i+\log\ell_i$
used to recompute the attention weights $A_{ij}=e^{S_{ij}-L_i}$.

We measured L1 and L2 data cache misses in separate runs using
PAPI~\citep{jagode2024advancements} and summed the counts over
all workers for the pass being measured. We report peak resident
memory above the inputs during the first run of each pass,
including space for the outputs.

\para{Recursive implementations}
We implemented both passes of all three versions of
Section~\ref{sec:dense-parallel} and refer to each implementation
by the name of its algorithm. In \textsc{ParAttentionShared}, the
two calls in each batch update disjoint rows of the shared arrays.

In \textsc{ParAttentionPrivate}, we use private buffers for $k$
levels, where $r=4^k$ is the root task budget, processing all four
children of a call concurrently. The parent merges their results
when they finish.

In either pass of \textsc{ParAttentionHybrid}, we use the number
$p$ of cores to choose the number $k$
of levels with private buffers. We start a counter at $p$ and
divide it by four at each level as long as it is divisible by
four. For $p\in\{48,80,112\}$, we divide twice before switching
to shared buffers. This gives the same subdivision as
Algorithm~\ref{alg:hybrid} with $r=4^2=16$.

Our implementations differ from the model analyzed in
Section~\ref{sec:dense-parallel} in two respects. We parallelize
initialization, merging, and normalization over rows only and
process the $d$ coordinates of a row with one vectorized operation.
We also allocate each private buffer from the heap instead of
reserving it in a preallocated array.

\para{Parameter selection}
The leaf side length $b$ determines when we switch from
recursion to dense matrix operations in Eigen. With shared
buffers, we stop spawning tasks at side length $g$ and continue
the recursion sequentially down to side length $b$. Thus, $b$
affects cache reuse and vectorization, while the grain size $g$
affects scheduling overhead and load balance.

We tuned each implementation separately on each machine.
At $N=2^{16}$, we selected the configuration with the lowest
median running time over a grid of parameter values. We used
this configuration for all $N$ (Tables~\ref{tab:dense-forward-tuning}
and~\ref{tab:dense-backward-tuning} in the Appendix).

\begin{table*}[t]
  \begin{minipage}[t]{0.49\textwidth}
    \vspace{0pt}
    \centering
  \caption{Dense forward pass at $N = 2^{20}$, $d = 64$, using all cores of each node. Runtime is the median over repetitions of the timing sweep; cache misses are medians from the PAPI sweep, summed over all worker threads. Memory is the peak resident memory the algorithm adds above its inputs ($Q$, $K$, $V$) during its first solve, including its outputs. The lowest value per architecture is in bold.}
  \label{tab:dense-forward-N1048576-memory}
  \tiny
\resizebox{\textwidth}{!}{
  \begin{tabular}{llrrrr}
    \toprule
    & & Runtime & Memory & \multicolumn{2}{c}{Cache misses} \\
    \cmidrule(lr){5-6}
    Architecture & Algorithm & (s) & (GiB) & L1 ($10^{12}$) & L2 ($10^{9}$) \\
    \midrule
    \multirow{4}{*}{\begin{tabular}[c]{@{}l@{}}Skylake\\48 cores\end{tabular}} & FlashAttention-2 & 129 & \textbf{0.261} & 2.17 & 69.5 \\
     & \textsc{ParAttentionPrivate} & 131 & 3.17 & \textbf{2.05} & 84.1 \\
     & \textsc{ParAttentionShared} & \textbf{123} & 0.542 & 2.24 & \textbf{28.1} \\
     & \textsc{ParAttentionHybrid} & 124 & 1.19 & 2.24 & 28.9 \\
    \midrule
    \multirow{4}{*}{\begin{tabular}[c]{@{}l@{}}Ice Lake\\80 cores\end{tabular}} & FlashAttention-2 & 60.7 & \textbf{0.272} & 2.06 & 69.1 \\
     & \textsc{ParAttentionPrivate} & \textbf{56.6} & 5.09 & \textbf{2.01} & 39.3 \\
     & \textsc{ParAttentionShared} & 58.0 & 0.574 & 2.14 & \textbf{20.5} \\
     & \textsc{ParAttentionHybrid} & 58.3 & 1.21 & 2.14 & 20.6 \\
    \midrule
    \multirow{4}{*}{\begin{tabular}[c]{@{}l@{}}Sapphire Rapids\\112 cores\end{tabular}} & FlashAttention-2 & 59.3 & \textbf{0.282} & 1.65 & 71.1 \\
     & \textsc{ParAttentionPrivate} & \textbf{56.8} & 4.69 & \textbf{1.22} & \textbf{21.7} \\
     & \textsc{ParAttentionShared} & 57.4 & 0.607 & 1.74 & 32.5 \\
     & \textsc{ParAttentionHybrid} & 60.4 & 1.24 & 1.73 & 34.3 \\
    \bottomrule
  \end{tabular}}

  \end{minipage}\hfill
  \begin{minipage}[t]{0.49\textwidth}
    \vspace{0pt}
    \centering
  \caption{ Dense backward pass at $N = 2^{20}$, $d = 64$, using all cores of each node. Runtime is the median over repetitions of the timing sweep; cache misses are medians from the PAPI sweep, summed over all worker threads. Memory is the peak resident memory the algorithm adds above its inputs ($Q$, $K$, $V$, $O$, $dO$) during its first solve, including its outputs. The lowest value per architecture is in bold.}
  \label{tab:dense-backward-N1048576-memory}
  \tiny
  \resizebox{\textwidth}{!}{
  \begin{tabular}{llrrrr}
    \toprule
    & & Runtime & Memory & \multicolumn{2}{c}{Cache misses} \\
    \cmidrule(lr){5-6}
    Architecture & Algorithm & (s) & (GiB) & L1 ($10^{12}$) & L2 ($10^{9}$) \\
    \midrule
    \multirow{5}{*}{\begin{tabular}[c]{@{}l@{}}Skylake\\48 cores\end{tabular}} & FlashAttention-2 (lock-free) & 369 & \textbf{0.767} & 6.08 & 145 \\
     & FlashAttention-2 (locking) & \textbf{251} & 0.768 & \textbf{3.89} & \textbf{123} \\
     & \textsc{ParAttentionPrivate} & 266 & 7.39 & 4.02 & 360 \\
     & \textsc{ParAttentionShared} & 356 & 0.791 & 6.02 & 126 \\
     & \textsc{ParAttentionHybrid} & 358 & 3.41 & 6.02 & 127 \\
    \midrule
    \multirow{5}{*}{\begin{tabular}[c]{@{}l@{}}Ice Lake\\80 cores\end{tabular}} & FlashAttention-2 (lock-free) & 178 & 0.778 & 5.83 & 140 \\
     & FlashAttention-2 (locking) & 125 & \textbf{0.773} & \textbf{3.69} & 107 \\
     & \textsc{ParAttentionPrivate} & \textbf{121} & 12.0 & 3.73 & 246 \\
     & \textsc{ParAttentionShared} & 174 & 0.831 & 5.79 & 95.1 \\
     & \textsc{ParAttentionHybrid} & 175 & 3.44 & 5.79 & \textbf{93.3} \\
    \midrule
    \multirow{5}{*}{\begin{tabular}[c]{@{}l@{}}Sapphire Rapids\\112 cores\end{tabular}} & FlashAttention-2 (lock-free) & 199 & 0.788 & 5.05 & 173 \\
     & FlashAttention-2 (locking) & 137 & \textbf{0.776} & 3.33 & 123 \\
     & \textsc{ParAttentionPrivate} & \textbf{109} & 13.3 & \textbf{3.26} & \textbf{53.8} \\
     & \textsc{ParAttentionShared} & 173 & 0.781 & 3.80 & 102 \\
     & \textsc{ParAttentionHybrid} & 190 & 3.77 & 5.00 & 128 \\
    \bottomrule
  \end{tabular}}

  \end{minipage}
\end{table*}

\subsection{Dense Forward Pass}

In our CPU implementation of FlashAttention-2, we divide $Q$,
$K$, and $V$ into blocks of $b$ rows each ($B_r=B_c=b$) and
use \texttt{cilk\_for} to process the query blocks in parallel.
Each task scans all key and value blocks and updates only its
own output rows. On all three machines, every dense forward
implementation except \textsc{ParAttentionPrivate} performed best
with $b=128$ during tuning.

At $N=2^{20}$, our fastest recursive implementation takes
$4$--$7\%$ less time than FlashAttention-2 on each machine
(Table~\ref{tab:dense-forward-N1048576-memory}).
\textsc{ParAttentionShared} is the fastest on Skylake and
\textsc{ParAttentionPrivate} on Ice Lake and Sapphire Rapids.
The four running times on each machine differ by at most $8\%$.

The small differences in running time can mask large differences
in space usage and cache performance. On Ice Lake, for example,
\textsc{ParAttentionShared} uses $0.574$\,GiB above the inputs and
incurs $20.5\times 10^9$ L2 misses. \textsc{ParAttentionPrivate} uses
$5.09$\,GiB and incurs $39.3\times 10^9$ L2 misses, yet finishes
$1.4$\,s earlier. On each machine, FlashAttention-2 incurs
$2.5$--$3.4$ times the minimum L2 miss count. L1 miss counts
differ by less than $10\%$ on Skylake and Ice Lake.

For $N\geq 2^{16}$, the running time per query--key pair varies
little with $N$ or the choice of implementation on a given machine
(Figure~\ref{fig:dense-forward} in the Appendix). For smaller $N$,
\textsc{ParAttentionShared} may expose too little parallelism to keep
all the cores busy. At $N=2^{12}$, for example, at most $N/g$
tasks can run concurrently, i.e., $8$ on Skylake and Sapphire
Rapids and $16$ on Ice Lake. Its running time doubles with $N$
up to $N=2^{14}$ on all three machines, as we expect when the
$\Theta(Nd)$ span dominates.

\textsc{ParAttentionHybrid} divides the grid into $16$ blocks of
side $N/4$ that can run concurrently. For the same grain size,
this shortens a longest dependence path by a factor of
$\sqrt r=4$. At $N=2^{12}$, \textsc{ParAttentionShared} takes
$3.3$--$4.7$ times as long as \textsc{ParAttentionHybrid}. The
advantage disappears as $N$ grows. At $N=2^{20}$, the hybrid
version takes $0.5$--$5\%$ more time than
\textsc{ParAttentionShared} and uses about twice the memory
($1.19$--$1.24$\,GiB versus $0.54$--$0.61$\,GiB).

\subsection{Dense Backward Pass}

Computing all three gradients in one traversal saves two
matrix products per leaf block. For $I\times J$, we compute
$Q_IK_J^\top$ and $\mathrm dO_I V_J^\top$ to obtain $a_{ij}$
and $h_{ij}$ in Equation~\eqref{eq:pair}. Three more products
give the contributions to $\mathrm dQ_I$, $\mathrm dK_J$, and
$\mathrm dV_J$. Separate traversals for $\mathrm dQ$ and for
$\mathrm dK$ and $\mathrm dV$ repeat the first two products,
increasing the total from five to seven.

We implemented two versions of the FlashAttention-2 backward pass
(Section~\ref{sec:flashatten2-dense-backwards} in the Appendix).
The \emph{locking} version computes all three gradients in one
traversal. Each task updates its own rows of $\mathrm dK$ and
$\mathrm dV$ and uses one lock per query block to update
$\mathrm dQ$. In the
\emph{lock-free} version, we first parallelize over key blocks
to compute $\mathrm dK$ and $\mathrm dV$ and then over query
blocks to compute $\mathrm dQ$.

Among our recursive implementations, only
\textsc{ParAttentionPrivate} computes all three gradients in
one traversal. Its private buffers eliminate the need for locks.
\textsc{ParAttentionShared} computes $\mathrm dQ$ in the first
traversal and $\mathrm dK$ and $\mathrm dV$ in the second.
\textsc{ParAttentionHybrid} also performs seven products per leaf block since
it uses \textsc{ParAttentionShared} in each of its $16$
subproblems.

For $N\geq 2^{15}$, the faster of the two implementations using
five products per block takes $22$--$37\%$ less time than the
fastest of the three using seven
(Figure~\ref{fig:dense-backward} in the Appendix).
At $N=2^{20}$, the reduction is $29$--$37\%$
(Table~\ref{tab:dense-backward-N1048576-memory}).
On Skylake and Ice Lake, the two groups incur
$3.7$--$4.0$ and $5.8$--$6.1$ trillion L1 cache misses,
respectively.

At $N=2^{20}$, the locking version of FlashAttention-2 is
fastest on Skylake and \textsc{ParAttentionPrivate} on Ice
Lake and Sapphire Rapids. Compared with the locking version,
\textsc{ParAttentionPrivate} takes $6\%$ more time on Skylake,
$3\%$ less on Ice Lake, and $20\%$ less on Sapphire Rapids.

The extra space required to avoid both locks and a second
traversal is substantial. At~$N=2^{20}$, \textsc{ParAttentionPrivate} uses
$7.4$--$13.3$\,GiB
above the inputs, about $10$--$17$ times the $0.8$\,GiB used
by either version of FlashAttention-2. \textsc{ParAttentionShared}
also uses about $0.8$\,GiB. \textsc{ParAttentionHybrid} uses $3.4$--$3.8$\,GiB
and takes at least as much time as \textsc{ParAttentionShared}
on each machine.

As in the forward pass, the hybrid version helps only on short
sequences. At $N=2^{12}$, \textsc{ParAttentionShared} takes
$1.3$--$2.8$ times as long as \textsc{ParAttentionHybrid}.
For $N\geq 2^{15}$, the two running times differ by less than
$2\%$ on Skylake and Ice Lake. On Sapphire Rapids, the hybrid
version is $7$--$18\%$ slower for $N\geq 2^{17}$.

\begin{figure*}[t]
  \centering
  \begin{minipage}[t]{0.49\textwidth}
    \centering
    \includegraphics[width=\linewidth]{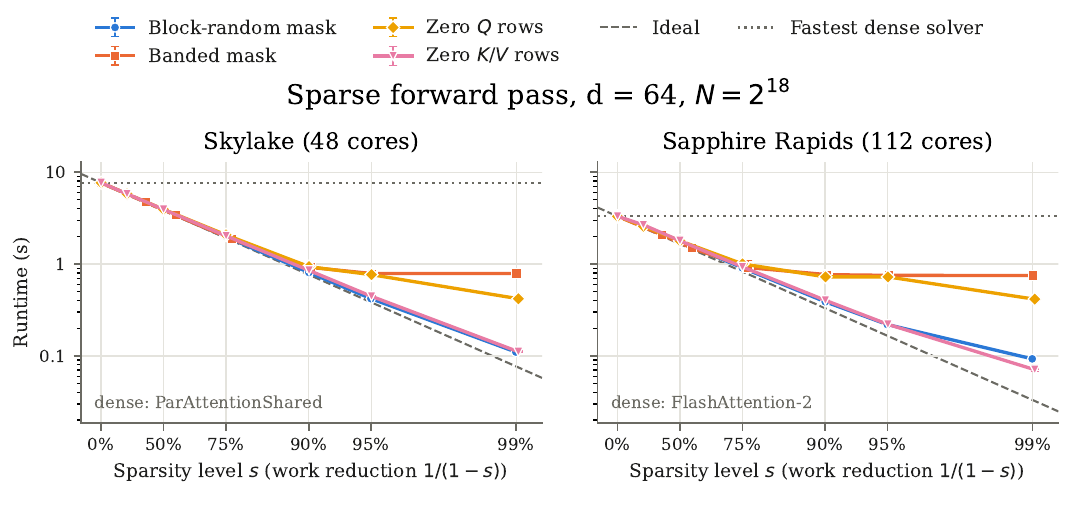}
  \end{minipage}\hfill
  \begin{minipage}[t]{0.49\textwidth}
    \centering
    \includegraphics[width=\linewidth]{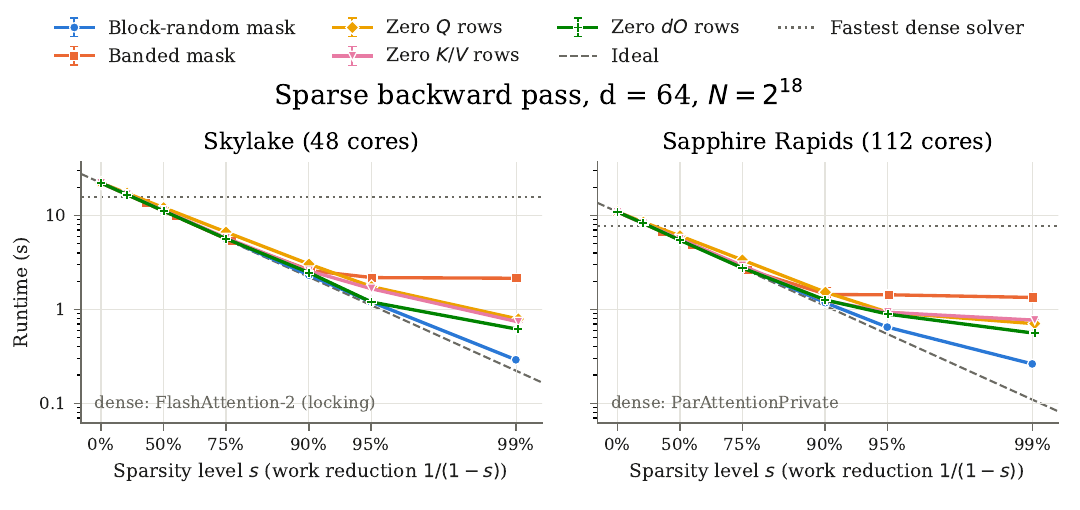}
  \end{minipage}
  \caption{Running times of the sparse forward (left) and backward (right)
    passes of \textsc{ParAttentionShared} on Skylake and Sapphire Rapids
    for $N=2^{18}$ and $d=64$. Each point gives the median of $10$ runs.
    The whiskers give the minimum and maximum. We plot the actual
    sparsity $s$ on a logarithmic scale in $1/(1-s)$. The dashed line
    gives $(1-s)t(0)$, where $t(0)$ is the time of the sparse
    implementation at zero sparsity. The dotted line gives the time of the
    fastest dense implementation of the same pass on the same machine.
    Figures~\ref{fig:sparsity-forward} and~\ref{fig:sparsity-backward}
    in the Appendix also include Ice Lake.}
  \label{fig:sparsity-combined}
\end{figure*}

\subsection{Sparse Forward and Backward Passes}

We extended both passes of \textsc{ParAttentionShared} to
exploit sparsity as described in Section~\ref{sec:sparsity}.
We tuned the resulting sparse forward and backward passes on
dense inputs at $N=2^{16}$ using the parameter grid for the
dense version of \textsc{ParAttentionShared}.

We built the mask quadtree and row prefix counts before
timing either pass. The timings include all accesses to these
structures. Each node stores the number $\sigma_X$ of allowed
pairs in its block. Full and empty children are implicit, and
only partial leaves store bitmaps. The work bounds in
Section~\ref{sec:analysis} assume a supplied quadtree and
include the work of identifying active rows and computing
their prefix counts.

\para{Sparsity patterns}
We varied one type of sparsity at a time, using nominal levels
of $0\%$, $25\%$, $50\%$, $75\%$, $90\%$, $95\%$, and $99\%$.
For a \emph{block-random mask} with nominal sparsity $s_0$,
we selected each $256\times256$ block independently with
probability $1-s_0$ and allowed all pairs in the selected
blocks. For a \emph{banded mask}, we allowed $(i,j)$ if
$|i-j|\leq w$ and varied the half-width $w$. In both cases,
we allowed every query to attend to its own key.

For numerical sparsity, we allowed all pairs and zeroed
randomly selected, aligned groups of $256$ consecutive rows.
We zeroed entire rows of $Q$ alone, of $K$ and $V$ jointly,
or, in the backward pass, of $\mathrm dO$ alone.

\para{Running times and speedups}
The actual sparsity $s$ can differ from the nominal level $s_0$.
For a mask, $s=1-\sigma/N^2$. For example, the pairs excluded
by a banded mask form two triangles and hence
$s=(N-w-1)(N-w)/N^2$. For numerical sparsity, $s$ is the
fraction of rows set to zero.

Let $t(s)$ denote the running time of a sparse implementation
at sparsity $s$. We compare $t(s)$ with $(1-s)t(0)$ to see how closely the
running time decreases in proportion to $1-s$
(Figure~\ref{fig:sparsity-combined}). We report the speedup
$t_{\rm dense}/t(s)$, where $t_{\rm dense}$ is the time of
the fastest dense implementation of the same pass on the same
machine at $N=2^{18}$.

At $s=0$, our sparse forward pass runs within $3\%$ of the
fastest dense forward implementation on Skylake and Sapphire
Rapids. The running time of our sparse backward pass is within
$4\%$ of that of the dense backward pass of
\textsc{ParAttentionShared}. Both backward
implementations perform seven matrix products per block.

The sparse backward pass must save enough work to offset the
two additional products. At $s=0$, it takes about $40\%$ more
time than the fastest dense backward pass, which performs only
five products per block. If $t(s)=(1-s)t(0)$, the two would
take the same time at $s=1-1/1.4\approx 0.29$.
For most patterns, we observe speedups of $0.9$--$1.0\times$
at $25\%$ sparsity and $1.3$--$1.4\times$ at $50\%$ sparsity.

Up to $75\%$ sparsity, the running time of either pass stays
within $25\%$ of $(1-s)t(0)$ for all patterns on all three
machines. At higher sparsity levels, the distribution of the
remaining work has a much larger effect on the speedup.

\para{Effect of the mask}
At $99\%$ sparsity, the block-random mask gives speedups of
$36$--$70\times$ in the forward pass and $29$--$54\times$ in
the backward pass. For the banded mask, increasing sparsity
from $90\%$ to $99\%$ increases the forward speedup only from
$4.3$--$8.4\times$ to $4.4$--$9.7\times$. We observe a similar
trend in the backward pass.

On Sapphire Rapids, for example, the two masks give forward
speedups of $36\times$ and $4.4\times$ at $99\%$ sparsity.
We attribute the smaller speedup for the banded mask in part
to the order in which we process the children of a diagonal
block. For a narrow band, most of the work lies in
$I_1\times J_1$ and $I_2\times J_2$. We process the two diagonal
children in successive batches, pairing each with an off-diagonal
child that has little work. Thus, the two calls with the most
work cannot run concurrently. This imbalance recurs as long
as the band is narrow relative to the block.

We could process the two diagonal children in one batch and
the two off-diagonal children in the other. The two calls in
each batch would have disjoint query and key intervals, thus
avoiding races in either pass.

\para{Effect of zero rows}
In the forward pass, zeroing $99\%$ of the rows of $K$ and $V$
jointly gives a speedup of $47$--$69\times$. Zeroing the same
fraction of the rows of $Q$ gives a smaller speedup. We
parallelize over queries, and zeroing key and value rows
leaves all query blocks available for parallel execution.
Zeroing $99\%$ of the query rows leaves only about $10$ of
the $2^{18}/256=1{,}024$ groups with nonzero queries. Each
such group must still process all the keys. For a given group,
we process the key blocks sequentially since they update the
same summaries.

In the backward pass, zero query rows can similarly limit the
parallelism in computing $\mathrm dQ$, and jointly zero key and
value rows can limit the parallelism in computing $\mathrm dK$
and $\mathrm dV$. At $99\%$ sparsity, these two patterns give
speedups of $10$--$21\times$. Zeroing the same fraction of
the rows of $\mathrm dO$ gives a speedup of $14$--$26\times$.
We evaluated only the shared-buffer version on sparse inputs.
It remains to be seen whether the sparse hybrid version of
Section~\ref{sec:sparse-parallel} can reduce the running time on
these inputs enough to justify the additional work and space
for private buffers.

\para{Limitations}
Since we tuned each CPU implementation separately on each
machine, our experiments do not isolate the effect of
cache-obliviousness on performance. We did not tune the root
task budget of \textsc{ParAttentionHybrid}, which our
implementation derives from the number of cores. For
\textsc{ParAttentionPrivate}, tuning selected the largest budget
in the grid on every machine and in both passes, so a larger
budget may be faster still. Our sparse speedups measure
the savings over dense execution after preprocessing. We have
yet to compare our sparse algorithms with other sparse CPU
implementations. We varied one type of sparsity at a time and
introduced numerical sparsity by zeroing entire rows. We leave experiments on inputs with both
types of sparsity or with runs of zeros within otherwise
nonzero rows for future work.

\para{Additional results in the appendix}
In Appendix~\ref{app-sec:experiments}, we describe our two CPU
implementations of the FlashAttention-2 backward pass and explain
the tradeoff between synchronization and recomputation. We also
give the parameter values selected for each machine and the
complete experimental results for both passes. For dense inputs,
we show how the running time and the number of cache misses per
query--key pair vary with $N$. For sparse inputs, we show how
the amount and distribution of sparsity affect the running time.

\section{Conclusion}

Our algorithms for exact self-attention on multicores use the
same recursive decomposition in both passes. On dense inputs,
our sequential in-place algorithms are I/O-optimal and optimally
cache-adaptive under the respective assumptions of
Theorems~\ref{thm:dense-sequential} and~\ref{thm:dense-ca}.
On sparse inputs, we skip masked blocks, aggregate contributions
from zero rows, and exploit runs of zeros within rows.

All three parallel versions preserve the $\Theta(N^2d)$ work
of each dense pass while offering different tradeoffs between
parallelism and space. At $N=2^{20}$ and $d=64$, replacing
shared buffers with private buffers reduced the backward
running time by $25$--$37\%$ on three Xeon systems, increasing
peak memory usage above the inputs from about $0.8$\,GiB to
$7.4$--$13.3$\,GiB. The reduction comes from computing all
three gradients in one traversal instead of two.

The hybrid version helped only on short sequences. At
$N=2^{12}$, the shared version took $3.3$--$4.7$ times as long
in the forward pass and $1.3$--$2.8$ times as long in the
backward pass. At $N=2^{20}$, the hybrid version was no faster
in either pass and used two to five times the memory.

The speedup from sparsity depends on the distribution of the
allowed pairs. At $99\%$ sparsity on Sapphire Rapids
($N=2^{18}$, $d=64$), block-random and banded masks gave
forward speedups of $36\times$ and $4.4\times$, respectively,
over the fastest dense implementation tested, excluding
preprocessing.

The substantial difference in speedup between the two masks
at the same level of sparsity raises a question we plan to
investigate in our future work. Having used the mask to
determine which blocks to skip, can we also use it to determine
which of the remaining blocks to process concurrently?

We plan to investigate this question first for banded masks.
For a narrow band, most of the work in a diagonal block lies
in its two diagonal children, which we currently process in
successive batches. We plan to process the two diagonal
children in one batch and the two off-diagonal children in
another. Since concurrent calls update disjoint rows of all
three gradient matrices, a single backward traversal would
suffice even on dense inputs. The shared and hybrid versions
would then use five matrix products per leaf block instead of
seven without allocating additional private buffers. We plan
to determine how much of the gap to
\textsc{ParAttentionPrivate} this closes on dense inputs.

We also plan to tune the root task budget $r$. Our
implementation of the hybrid version fixes $r=16$ on all three
machines, and the private version performed best with the
largest budget we tried. We expect the choice of $r$ to matter
most for short sequences, where the span of the shared version
limits its speedup.

More generally, how much parallelism can we exploit for an
arbitrary nonempty mask $P$? Let $\Delta$ be the maximum number
of ones in any row or column of $P$. At least $\Delta$ batches
are necessary if no two pairs in a batch share a query or key.
Can we form and process $O(\Delta)$ such batches directly
from the compressed quadtree in $O(\Delta(d+\log N))$ span,
$O(Nd+\sigma d+\nu(P))$ work, and $O(Nd)$ space? Can we
achieve the same span while scheduling blocks to exploit
temporal locality and attain tight, mask-dependent I/O bounds?

Finally, we plan to compare our algorithms with other multicore
implementations on inputs exhibiting both types of sparsity,
evaluate the sparse hybrid version of
Section~\ref{sec:sparse-parallel}, and determine how many
attention heads must share a mask to amortize the cost of
constructing its quadtree.

\begin{acks}
This material is based upon work supported in part by the
\grantsponsor{NSF}{National Science Foundation}{https://www.nsf.gov}
under Grant No.~\grantnum{NSF}{CCF-2318633}.
\end{acks}

\FloatBarrier
\clearpage
\phantomsection\label{main-references-start}
\bibliographystyle{mlsys2025}
\bibliography{mlsys2027_references}
\clearpage
\section*{AI Usage Disclosure}
Claude Code was used to assist with implementation, the development of benchmarking scripts, and the analysis and reporting of experimental results. OpenAI's ChatGPT/Codex was used to assist with drafting, editorial consistency checks, correctness verification, LaTeX integration, and compilation checks. The authors remain responsible for the correctness, originality, and integrity of the work and its references.
\clearpage

\twocolumn[{\centering\Huge\sc\bfseries Appendices\par\vspace{0.3in}}]
\appendix
\numberwithin{equation}{section}
\numberwithin{algorithm}{section}
\numberwithin{table}{section}
\numberwithin{figure}{section}
\providecommand{\theHalgorithm}{}
\renewcommand{\theHalgorithm}{\thesection.\arabic{algorithm}}

\section{Work and Space Bounds for Zero Rows}
\label{app:zero-row-work}

We prove the bounds in the last three rows of
Table~\ref{tab:work}. We assume that there is no mask or score bias
and exploit one type of zero row at a time. A row is zero if
all its entries are exactly zero. Let $T_1^{\mathrm{fwd}}$ and $T_1^{\mathrm{bwd}}$ denote
the work of the forward and backward passes, respectively.
Space includes the outputs and excludes the read-only inputs.

Suppose that we process $u$ queries against all $N$ keys.
At depth $t$, at most $u$ query intervals contain any of these
queries, and each is paired with at most $2^t$ key intervals.
Only these blocks can have children. Counting the root and
all four children of each block we subdivide, we test at most
\[
 1+4u\sum_{t=0}^{\log_2(N/b)-1}2^t=O(1+Nu)
\]
blocks. The same bound holds for $u$ keys and all $N$ queries.
Each test takes $O(1)$ time since we use prefix sums and
$b=\Theta(1)$.

We spend $\Theta(d)$ work on each of the $Nu$ pairs. Scanning the
inputs, building the prefix sums, and writing the dense outputs
take $\Theta(Nd)$ work in all, even when $u=0$. Computing all
$D_i=\mathrm dO_i O_i^\top$ in the backward pass takes $O(Nd)$
work. Thus, excluding the zero rows we handle separately, the
work is $\Theta(Nd+Nud)$. The outputs occupy $\Theta(Nd)$
words. The prefix sums, row normalizers, array $D$, and
recursion stack use $O(N)$ words.

\begin{theorem}[Jointly zero rows of $K$ and $V$]
\label{thm:work-zero-kv}
Let $z_{KV}$ be the number of indices $j$ for which
$k_j=v_j=\mathbf0$, and let $\bar z_{KV}=N-z_{KV}$. Each
pass takes $\Theta(Nd+N\bar z_{KV}d)$ work and uses
$\Theta(Nd)$ space.
\end{theorem}
\begin{proof}
If $k_j=v_j=\mathbf0$, then $S_{ij}=0$ for every query $i$.
Hence, position $j$ contributes $\mathbf0$ to the numerator
of $O_i$ and $e^0=1$ to its denominator.
If $z_{KV}>0$, we therefore initialize each query summary to
$(0,z_{KV},\mathbf0)$. Otherwise, we use the empty summary.

In the backward pass, we use the final $m_i$ and $\ell_i$ to
recover the weight $a_i^0=e^{-m_i}/\ell_i$ common to all
$z_{KV}$ positions for query $i$. Since $v_j=\mathbf0$,
the derivative with respect to $S_{ij}$ is $-a_i^0D_i$.
Since $k_j=\mathbf0$, the pair contributes nothing to
$\mathrm dQ_i$. Thus, for every such $j$,
\[
 \mathrm dK_j=-\frac{1}{\sqrt d}\sum_{i=1}^N a_i^0D_iq_i,
 \qquad
 \mathrm dV_j=\sum_{i=1}^N a_i^0\,\mathrm dO_i.
\]
We compute the two vectors once and copy them to the
corresponding gradient rows. Each row receives a single copy
since the $z_{KV}$ positions are distinct inputs. We omit this
step if $z_{KV}=0$.

In either pass, the jointly zero rows take $O(Nd)$ work and
$O(d)$ extra space. Setting $u=\bar z_{KV}$ for the remaining
keys gives the desired bounds.
\end{proof}

\begin{theorem}[Zero rows of $Q$]
\label{thm:work-zero-q}
Let $z_Q$ be the number of zero rows of $Q$, and let
$\bar z_Q=N-z_Q$. Then
\[
\begin{aligned}
 T_1^{\mathrm{fwd}}&=\Theta(Nd+N\bar z_Qd),\\
 T_1^{\mathrm{bwd}}&=\Theta\!\bigl(Nd+N\bar z_Qd\\
 &\qquad{}+\min\{z_QNd,(N+z_Q)d^2\}\bigr).
\end{aligned}
\]
Each pass uses $\Theta(Nd)$ space.
\end{theorem}
\begin{proof}
In each pass, the $\bar z_Q$ nonzero queries account for
$N\bar z_Q$ pairs. Let $Z_Q=\{i:q_i=\mathbf0\}$.

For every $i\in Z_Q$, all $N$ scores are zero. Thus, each
value has weight $1/N$. We compute the sum $g=\sum_{j=1}^N v_j$
once and use the summary $(0,N,g)$ for every $i\in Z_Q$.
This takes $O(Nd)$ work and $O(d)$ additional space and
gives the forward bound.

Since $q_i=\mathbf0$ for $i\in Z_Q$, these queries contribute
nothing to $\mathrm dK$. They contribute the same vector
$N^{-1}\sum_{i\in Z_Q}\mathrm dO_i$ to every row of $\mathrm dV$.
Computing this vector once and adding it to all $N$ rows takes
$O(Nd)$ work.

A zero query can have a nonzero gradient. For $i\in Z_Q$,
\[
\begin{aligned}
 \mathrm dQ_i
 &=\frac{1}{N\sqrt d}\sum_{j=1}^N
       (\mathrm dO_i v_j^\top-D_i)k_j\\
 &=\frac{\mathrm dO_i C-D_i k_\Sigma}{N\sqrt d},
\end{aligned}
\]
where $C=V^\top K=\sum_{j=1}^N v_j^\top k_j$ and
$k_\Sigma=\sum_{j=1}^N k_j$.

If $z_Q>0$, evaluating the sum directly for all zero queries
takes $\Theta(z_QNd)$ work. Alternatively, we can form $C$ and
$k_\Sigma$ once in $\Theta(Nd^2)$ work and compute each of
the $z_Q$ products $\mathrm dO_i C$ in $\Theta(d^2)$ work.
We use the second method if $(N+z_Q)d^2<z_QNd$ and the first
otherwise. If $z_Q=0$, we omit both computations.

In the direct method we visit all $N^2$ pairs, so their work
absorbs the $O(N^2)$ block tests. When we form $C$, only the
$\bar z_Q$ nonzero queries enter the recursion. This gives the
stated backward bound.

The test for forming $C$ implies $d<z_QN/(N+z_Q)<N$.
Hence, $C$ occupies $d^2<Nd$ words.
\end{proof}

\begin{theorem}[Zero rows of $\mathrm dO$]
\label{thm:work-zero-do}
Let $\bar z_{\mathrm dO}$ be the number of nonzero rows of
$\mathrm dO$. Then
\[
 T_1^{\mathrm{fwd}}=\Theta(N^2d),\qquad
 T_1^{\mathrm{bwd}}=\Theta(Nd+N\bar z_{\mathrm dO}d).
\]
Each pass uses $\Theta(Nd)$ space.
\end{theorem}
\begin{proof}
The forward pass is independent of $\mathrm dO$ and processes
all $N^2$ pairs. In the backward pass, if $\mathrm dO_i=\mathbf0$,
then $D_i=0$ and, for every $j$,
\[
 h_{ij}=a_{ij}(\mathrm dO_i v_j^\top-D_i)=0,\qquad
 a_{ij}\,\mathrm dO_i=\mathbf0.
\]
Thus, query $i$ contributes nothing to any of the three
gradients. Other queries may still contribute to
$\mathrm dK_i$ and $\mathrm dV_i$. We therefore process each of
the $\bar z_{\mathrm dO}$ remaining queries against all $N$ keys.
The bound includes the $\Theta(Nd)$ work of initializing the
gradients even when $\bar z_{\mathrm dO}=0$.
\end{proof}

\section{Experimental Details and Additional Results}
\label{app-sec:experiments}

In this appendix, we describe our two CPU implementations of
the FlashAttention-2 backward pass and explain the tradeoff
between synchronization and recomputation. We also give the
parameter values we selected for each machine and the complete
results of the experiments reported in
Section~\ref{sec:experimental-details}.

\subsection{The FlashAttention-2 Backward Pass on Multicores}
\label{sec:flashatten2-dense-backwards}

Parallelizing the backward pass over key blocks can give rise
to races when we update $\mathrm dQ$. Suppose we assign each
block $J$ of keys and values to a task that visits all query
blocks. Only this task updates $\mathrm dK_J$ and
$\mathrm dV_J$. However, for every query block $I$, all tasks
contribute to $\mathrm dQ_I$. We can avoid races by computing
$\mathrm dQ$ in a separate traversal or by synchronizing the
updates to $\mathrm dQ_I$.

\paragraph{Computing the gradients.}
In both versions, an untimed forward pass supplies the output
$O$ and the log normalizer $L_i=m_i+\log\ell_i$ for each
query $i$. We compute $D_i=\mathrm dO_i O_i^\top$ once per
query.
For each block $I\times J$, we use two matrix products to
compute the scores and the derivatives of the loss with
respect to the attention weights,
\[
S_{I,J}=Q_I K_J^\top/\sqrt d,\qquad
\mathrm dA_{I,J}=\mathrm dO_I V_J^\top.
\]
For each $(i,j)\in I\times J$, we recompute the attention
weight $a_{ij}$ and use it to compute the derivative $h_{ij}$
of the loss with respect to $S_{ij}$,
\[
a_{ij}=e^{S_{ij}-L_i},\qquad
h_{ij}=a_{ij}(\mathrm dA_{ij}-D_i).
\]
Let $A_{I,J}=(a_{ij})$ and $H_{I,J}=(h_{ij})$. The three
gradient updates in Equation~\eqref{eq:pair} require three
more matrix products per block. In matrix form, we have
\[
\begin{aligned}
\mathrm dQ_I &\mathrel{+}= H_{I,J}K_J/\sqrt d,\\
\mathrm dK_J &\mathrel{+}= H_{I,J}^\top Q_I/\sqrt d,\\
\mathrm dV_J &\mathrel{+}= A_{I,J}^\top\mathrm dO_I.
\end{aligned}
\]

\paragraph{Lock-free version.}
We traverse the grid of query--key pairs twice. In the first
traversal, we parallelize over key blocks and compute
$\mathrm dK$ and $\mathrm dV$. In the second, we parallelize
over query blocks and compute $\mathrm dQ$. Since only one
task writes to any given gradient row, we need no locks.
Recomputing $Q_I K_J^\top$ and $\mathrm dO_I V_J^\top$ in
the second traversal increases the number of matrix products
per block from five to seven.

\paragraph{Locking version.}
We parallelize over key blocks and compute all three gradients
in one traversal using five matrix products per block. We
associate a spinlock with each query block $I$. A task acquires
the lock before adding its contribution to $\mathrm dQ_I$ and
releases it immediately afterward. To reduce contention, we
start different tasks at different query blocks. The GPU
implementation of FlashAttention-2 uses atomic additions to
update $\mathrm dQ_I$~\citep{flashattention2}.

\subsection{Choice of Parameter Values}

We tuned each implementation separately on each of the three
types of Stampede3 nodes (Table~\ref{tab:architectures}).
Tables~\ref{tab:dense-forward-tuning}
and~\ref{tab:dense-backward-tuning} give the parameter values
that minimized the median running time of each dense pass at
$N=2^{16}$ and $d=64$. We used these values for all sequence
lengths.

In our recursive algorithms, $b$ is the side length of a leaf
block. With shared buffers, we stop spawning tasks at side
length $g$ and continue the recursion sequentially down to
side length $b$. In FlashAttention-2, $b$ is the number of
rows in each query or key block.

The root task budget $r=4^k$ specifies how many blocks we
obtain after $k$ levels of recursion with private buffers.
Tables~\ref{tab:dense-forward-tuning}
and~\ref{tab:dense-backward-tuning} give both $r$ and the
initial value $q_{\rm init}$ of the counter used by the
implementation. For both passes of \textsc{ParAttentionPrivate}, we set
$q_{\rm init}=r$. The grid contained three values of $r$ near
the number of cores, namely $16$, $64$, and $256$ on Skylake
and $64$, $256$, and $1024$ on Ice Lake and Sapphire Rapids.
Tuning selected the largest value in every case.

In \textsc{ParAttentionHybrid}, we set $q_{\rm init}=p$, the number of
cores. At each level, we divide the counter by four if it
is divisible by four. Otherwise, we switch to shared buffers.
After two levels, the counter is $48/16=3$ on Skylake,
$80/16=5$ on Ice Lake, and $112/16=7$ on Sapphire Rapids.
Thus, on all three machines, we switch at $k=2$, which
corresponds to $r=16$ in Algorithm~\ref{alg:hybrid}.
We tuned only $b$ and $g$ for this version.

The grain size also limits the parallelism within each of the
$16$ blocks, which have side $N/4$. In the backward pass on
Sapphire Rapids, tuning selected $g=1024$. At $N=2^{12}$, each
block then has side $g$, and we process it sequentially.

\subsection{Measurements}

\begin{figure*}[tp]
  \centering
  \includegraphics[width=0.96\textwidth]{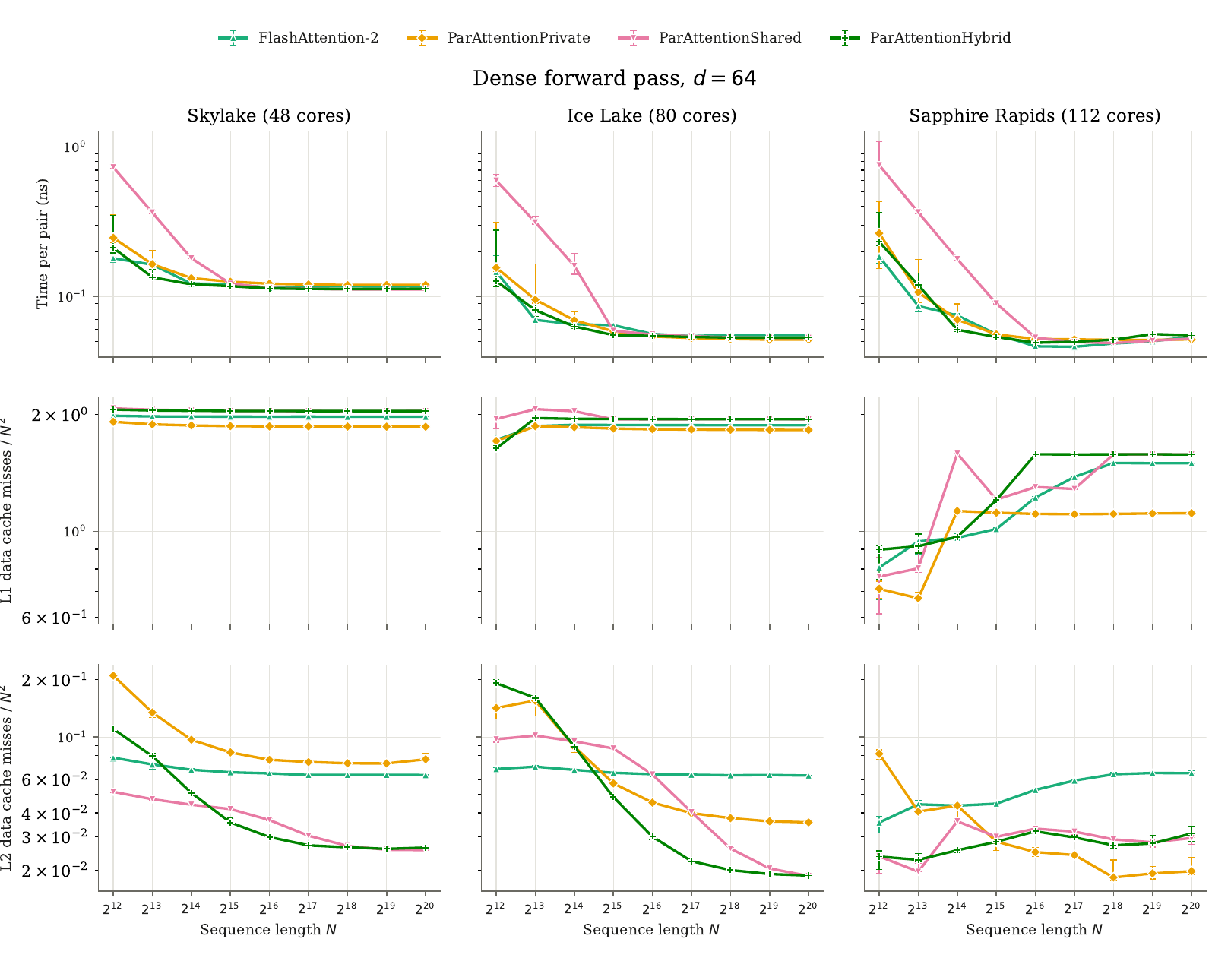}
  \caption{Dense forward pass on Stampede3 using all cores of
  one node of each type ($d=64$).
  The top row gives the median running time per query--key
  pair over $10$ runs. The whiskers give the minimum and
  maximum. The middle and bottom rows give the L1 and L2
  data cache miss counts per pair, respectively. We summed
  the counts over all workers before dividing by $N^2$.}
  \label{fig:dense-forward}
\end{figure*}

\begin{figure*}[tp]
  \centering
  \includegraphics[width=0.96\textwidth]{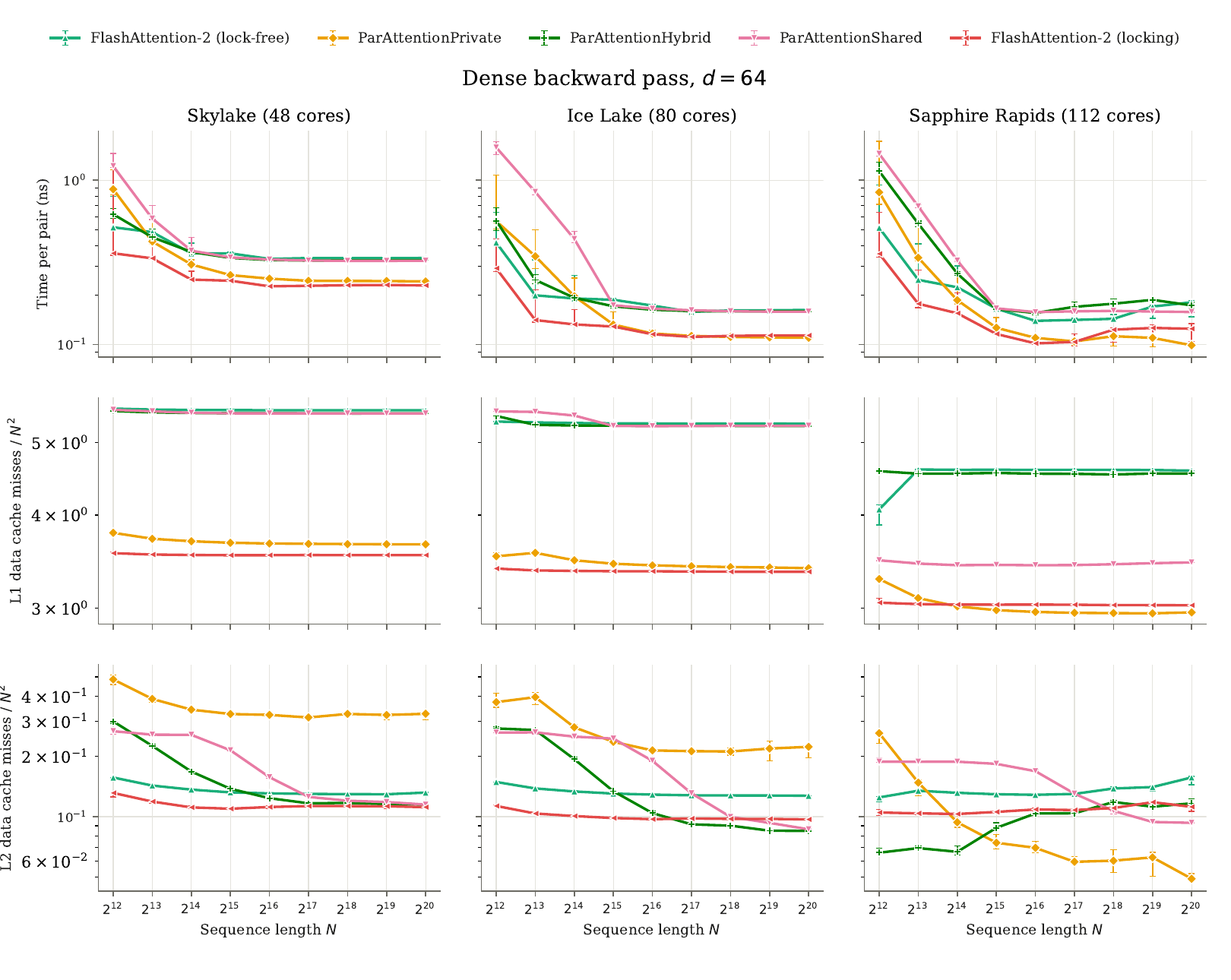}
  \caption{Dense backward pass on Stampede3 using all cores of
  one node of each type ($d=64$).
  The top row gives the median running time per query--key
  pair over $10$ runs, excluding the forward pass. The whiskers
  give the minimum and maximum. The middle and bottom rows
  give the L1 and L2 data cache miss counts per pair,
  respectively. We summed the counts over all workers before
  dividing by $N^2$.}
  \label{fig:dense-backward}
\end{figure*}

\paragraph{Dense inputs.}
We fixed $d=64$ and varied $N$ from $2^{12}$ to $2^{20}$.
Figures~\ref{fig:dense-forward} and~\ref{fig:dense-backward}
give the running time and the L1 and L2 data cache miss
counts per query--key pair. We divided the running time of
each pass by $N^2$, the number of pairs processed. We
measured cache misses in separate runs using
PAPI~\citep{jagode2024advancements}. For each cache level,
we summed the counts over all workers and divided the sum
by $N^2$.

\begin{figure*}[tp]
  \centering
  \includegraphics[width=0.96\textwidth]{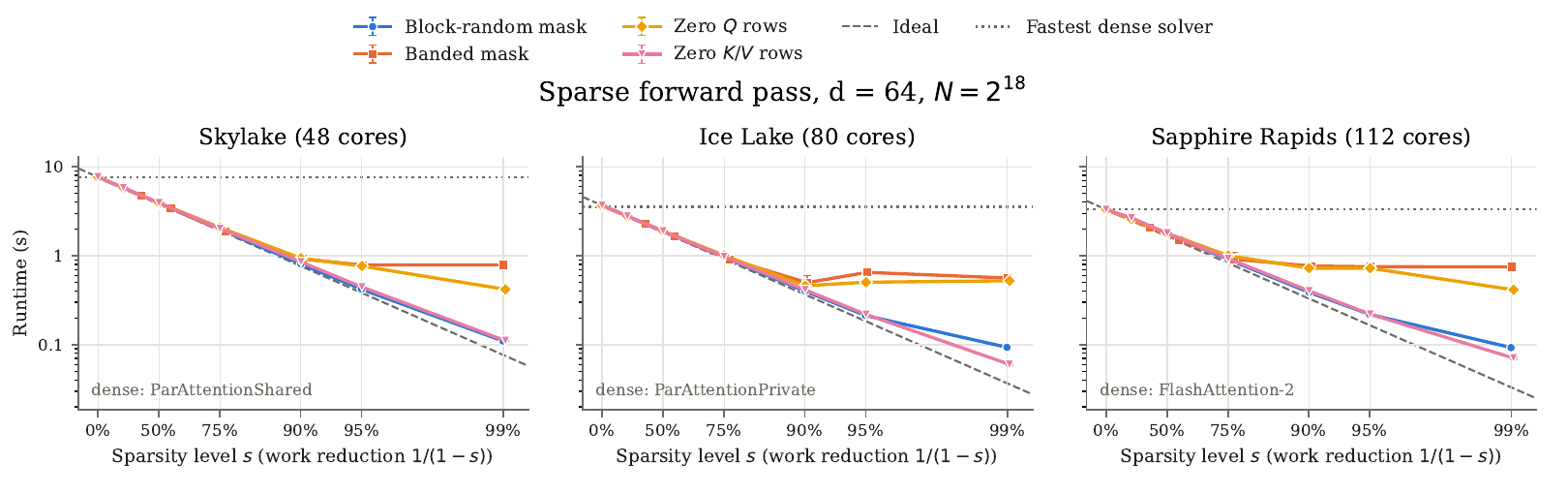}
  \caption{Running time of the sparse forward pass of
  \textsc{ParAttentionShared} at
  $N=2^{18}$ and $d=64$, excluding preprocessing.
  The actual sparsity $s$ is the
  fraction of pairs excluded by the mask or of rows set to
  zero. We use a logarithmic scale in $1/(1-s)$ on the
  horizontal axis. Each point gives the median of $10$ runs,
  and the whiskers give the minimum and maximum. The dashed
  line gives $(1-s)t(0)$, where $t(0)$ is the time of
  the sparse forward pass at zero sparsity. The dotted line
  gives the time of the fastest dense forward implementation
  tested on the same machine at the same $N$.}
  \label{fig:sparsity-forward}
\end{figure*}

\begin{figure*}[tp]
  \centering
  \includegraphics[width=0.96\textwidth]{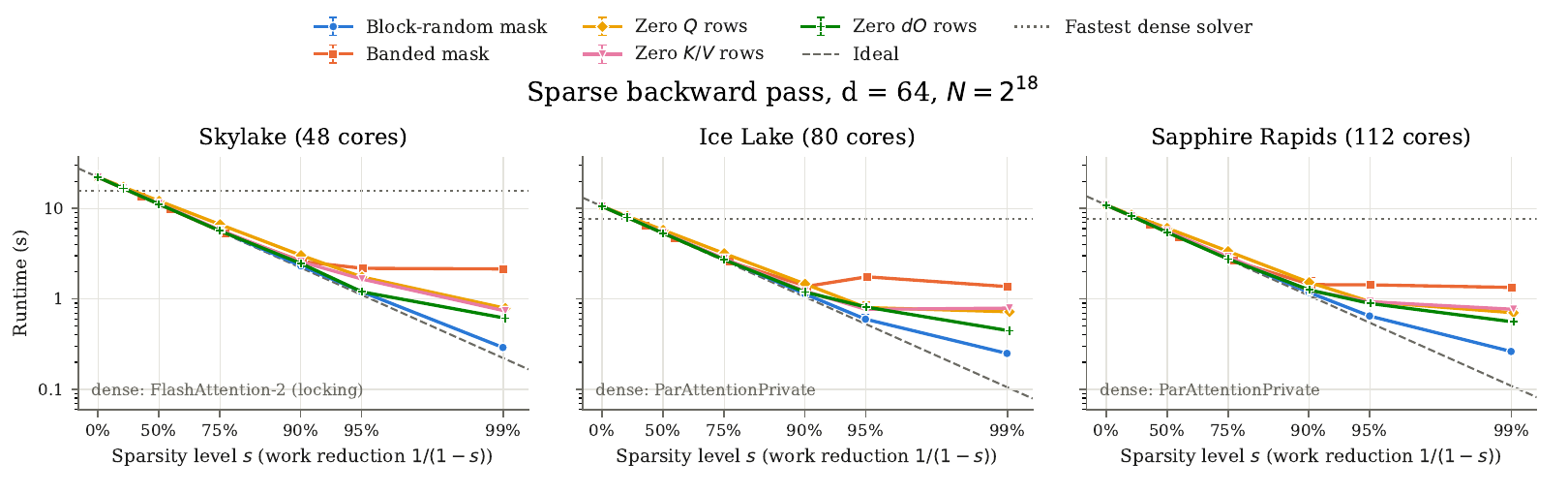}
  \caption{Running time of the sparse backward pass of
  \textsc{ParAttentionShared} at
  $N=2^{18}$ and $d=64$, excluding preprocessing.
  In addition to the four sparsity
  patterns in Figure~\ref{fig:sparsity-forward}, we varied the
  fraction of rows of $\mathrm dO$ set to zero. Each point gives
  the median of $10$ runs, and the whiskers give the minimum
  and maximum. The dashed line gives $(1-s)t(0)$, where $t(0)$
  is the time of the sparse backward pass at zero sparsity.
  The dotted line gives the time of the fastest dense backward
  implementation tested on the same machine at the same $N$.}
  \label{fig:sparsity-backward}
\end{figure*}

\paragraph{Sparse inputs.}
We fixed $N=2^{18}$ and $d=64$ and varied one type of sparsity
at a time (Figures~\ref{fig:sparsity-forward}
and~\ref{fig:sparsity-backward}). For the block-random mask,
we selected aligned $256\times256$ blocks independently.
For the banded mask, we varied the half-width of the band.
Both masks allowed every query to attend to its own key.
These distributions differ from the one used to derive
the expected bounds in Section~\ref{sec:sparse-io}, where
we choose $\sigma$ individual pairs uniformly without
replacement.

We introduced numerical sparsity by zeroing entire rows
in randomly selected, aligned groups of $256$ consecutive
rows. We zeroed rows of $Q$ alone, of $K$ and $V$ jointly,
or, in the backward pass, of $\mathrm dO$ alone.

We built the mask quadtree and computed the prefix counts of
active rows before timing either pass. The timings include
all accesses to these data structures during the pass.
In deriving the work bound in Equation~\eqref{eq:instance},
we assume that the quadtree is part of the input. We include
the work of identifying active rows and computing their
prefix counts.

\begin{table*}[tp]
  \centering
  \begin{minipage}[t]{0.445\textwidth}
    \vspace{0pt}
      \centering
  \caption{Parameters chosen by tuning for the dense forward pass at $N = 2^{16}$, $d = 64$: leaf side length $b$ (rows per block for FlashAttention-2), grain size $g$, root task budget $r$ and initial counter value $q_{\rm init}$, minimizing median runtime over the grid. -- marks a parameter the algorithm does not take.}
  \label{tab:dense-forward-tuning}
  \small
  \setlength{\tabcolsep}{4pt}
  \begin{tabular}{@{}llrrrr@{}}
    \toprule
    Architecture & Algorithm & $b$ & $g$ & $r$ & $q_{\rm init}$ \\
    \midrule
    \multirow{4}{*}{\begin{tabular}[c]{@{}l@{}}Skylake\\48 cores\end{tabular}} & FlashAttention-2 & 128 & -- & -- & -- \\
     & \textsc{ParAttentionPrivate} & 256 & -- & 256 & 256 \\
     & \textsc{ParAttentionShared} & 128 & 512 & -- & -- \\
     & \textsc{ParAttentionHybrid} & 128 & 256 & 16 & 48 \\
    \midrule
    \multirow{4}{*}{\begin{tabular}[c]{@{}l@{}}Ice Lake\\80 cores\end{tabular}} & FlashAttention-2 & 128 & -- & -- & -- \\
     & \textsc{ParAttentionPrivate} & 256 & -- & 1024 & 1024 \\
     & \textsc{ParAttentionShared} & 128 & 256 & -- & -- \\
     & \textsc{ParAttentionHybrid} & 128 & 128 & 16 & 80 \\
    \midrule
    \multirow{4}{*}{\begin{tabular}[c]{@{}l@{}}Sapphire Rapids\\112 cores\end{tabular}} & FlashAttention-2 & 128 & -- & -- & -- \\
     & \textsc{ParAttentionPrivate} & 64 & -- & 1024 & 1024 \\
     & \textsc{ParAttentionShared} & 128 & 512 & -- & -- \\
     & \textsc{ParAttentionHybrid} & 128 & 512 & 16 & 112 \\
    \bottomrule
  \end{tabular}

  \end{minipage}\hfill
  \begin{minipage}[t]{0.54\textwidth}
    \vspace{0pt}
      \centering
  \caption{Parameters chosen by tuning for the dense backward pass at $N = 2^{16}$, $d = 64$: leaf side length $b$ (rows per block for FlashAttention-2), grain size $g$, root task budget $r$ and initial counter value $q_{\rm init}$, minimizing median runtime over the grid. -- marks a parameter the algorithm does not take.}
  \label{tab:dense-backward-tuning}
  \small
  \setlength{\tabcolsep}{4pt}
  \begin{tabular}{@{}llrrrr@{}}
    \toprule
    Architecture & Algorithm & $b$ & $g$ & $r$ & $q_{\rm init}$ \\
    \midrule
    \multirow{5}{*}{\begin{tabular}[c]{@{}l@{}}Skylake\\48 cores\end{tabular}} & FlashAttention-2 (lock-free) & 128 & -- & -- & -- \\
     & FlashAttention-2 (locking) & 128 & -- & -- & -- \\
     & \textsc{ParAttentionPrivate} & 256 & -- & 256 & 256 \\
     & \textsc{ParAttentionShared} & 128 & 256 & -- & -- \\
     & \textsc{ParAttentionHybrid} & 128 & 256 & 16 & 48 \\
    \midrule
    \multirow{5}{*}{\begin{tabular}[c]{@{}l@{}}Ice Lake\\80 cores\end{tabular}} & FlashAttention-2 (lock-free) & 128 & -- & -- & -- \\
     & FlashAttention-2 (locking) & 128 & -- & -- & -- \\
     & \textsc{ParAttentionPrivate} & 256 & -- & 1024 & 1024 \\
     & \textsc{ParAttentionShared} & 128 & 256 & -- & -- \\
     & \textsc{ParAttentionHybrid} & 128 & 256 & 16 & 80 \\
    \midrule
    \multirow{5}{*}{\begin{tabular}[c]{@{}l@{}}Sapphire Rapids\\112 cores\end{tabular}} & FlashAttention-2 (lock-free) & 128 & -- & -- & -- \\
     & FlashAttention-2 (locking) & 128 & -- & -- & -- \\
     & \textsc{ParAttentionPrivate} & 128 & -- & 1024 & 1024 \\
     & \textsc{ParAttentionShared} & 64 & 256 & -- & -- \\
     & \textsc{ParAttentionHybrid} & 128 & 1024 & 16 & 112 \\
    \bottomrule
  \end{tabular}

  \end{minipage}
\end{table*}

\begin{table}[t]
  \centering
  \caption{Stampede3 node types used in the experiments: Intel Xeon Platinum 8160 (Skylake), Platinum 8380 (Ice Lake)
    and CPU Max 9480 (Sapphire Rapids). Clocks are base--maximum turbo. Each node runs one hardware thread per core,
    and every experiment uses all cores of one node. L1 and L2 are private to a core; L3 is shared by
    the cores of a socket. The Sapphire Rapids nodes have no DDR memory; their 128\,GB is on-package
    HBM2e.}
  \label{tab:architectures}
  \small
  \setlength{\tabcolsep}{3pt}
  \begin{tabular}{@{}llll@{}}
    \toprule
     & Skylake & Ice Lake & \begin{tabular}[b]{@{}l@{}}Sapphire\\Rapids\end{tabular} \\
    \midrule
    Xeon model & 8160 & 8380 & Max 9480 \\
    Sockets $\times$ cores & $2 \times 24$ & $2 \times 40$ & $2 \times 56$ \\
    Clock (GHz) & 2.1--3.7 & 2.3--3.4 & 1.9--3.5 \\
    Memory (GB) & 192 DDR4 & 256 DDR4 & 128 HBM2e \\
    DDR4 rate (MT/s) & 2666 & 3200 & -- \\
    NUMA nodes & 2 & 2 & 2 \\
    \midrule
    L1d/core (KB) & 32 & 48 & 48 \\
    L2/core (MB) & 1 & 1.25 & 2 \\
    L3/socket (MB) & 33 & 60 & 112.5 \\
    \bottomrule
  \end{tabular}
\end{table}

\end{document}